\documentclass{article}

\usepackage{microtype}
\usepackage{graphicx}
\usepackage{booktabs}
\usepackage[hyperfootnotes=false]{hyperref}

\usepackage[preprint]{icml2027}
\usepackage{amsmath,amssymb,amsthm}
\usepackage{aliascnt}
\usepackage[capitalize,noabbrev]{cleveref}

\numberwithin{equation}{section}
\newtheorem{theorem}{Theorem}
\newaliascnt{lemma}{theorem}
\newtheorem{lemma}[lemma]{Lemma}
\aliascntresetthe{lemma}
\newaliascnt{proposition}{theorem}
\newtheorem{proposition}[proposition]{Proposition}
\aliascntresetthe{proposition}
\newtheorem{corollary}{Corollary}[theorem]
\newtheorem{claim}{Claim}[subsection]
\crefname{claim}{Claim}{Claims}
\crefname{corollary}{Corollary}{Corollaries}
\newtheorem*{mainresult}{Main theorem (informal)}
\newtheorem*{reduction}{The reduction (informal)}
\newcommand{\eps}{\varepsilon}
\newcommand{\supp}{\operatorname{supp}}

\icmltitlerunning{Does Regret Matching Converge in Potential Games?}
\renewcommand{\today}{December 18, 2026}
\hypersetup{pdfsubject={Preprint}}
\begin{document}

\twocolumn[
  \icmltitle{Does Regret Matching Converge in Potential Games?}
  \icmlsetsymbol{equal}{*}
  \begin{icmlauthorlist}
    \icmlauthor{Tingyi Lin}{equal,tropic,uiuc}
    \icmlauthor{Qingyun Qian}{equal,hkustgz}
    \icmlauthor{Yichen Shi}{equal,zuel}
    \icmlauthor{Jiazhuo Li}{equal,umich}
  \end{icmlauthorlist}
  \icmlaffiliation{tropic}{Tropic Research Institute.\space}
  \icmlaffiliation{uiuc}{University of Illinois Urbana-Champaign.\space}
  \icmlaffiliation{hkustgz}{The Hong Kong University of Science and Technology (Guangzhou).\space}
  \icmlaffiliation{zuel}{Zhongnan University of Economics and Law.\space}
  \icmlaffiliation{umich}{University of Michigan, Ann Arbor}
  \icmlcorrespondingauthor{Tingyi Lin}{tingyi3@illinois.edu}
  \icmlkeywords{Regret matching, potential games, learning in games, Nash equilibrium}
  \vskip 0.3in
]

\printAffiliationsAndNotice{\icmlEqualContribution\unskip.\space}
\begin{abstract}
  We study regret matching (RM) and RM$+$ in finite exact potential
  games with full expected payoffs and zero initial regrets. Taking
  turns or resetting negative regrets to zero suffices to approach
  the Nash set. With alternating updates, both rules converge to a
  single Nash equilibrium. With simultaneous updates, the squared
  Nash gaps under RM$+$ are summable. For simultaneous RM we
  construct a common-payoff game with two actions per player where,
  from uniform play, the Nash gap stays bounded away from zero.
  Such an example requires at least four players. We turn the time
  spent near each profile into a lower bound on the Nash gap in a
  larger game. If action payoffs are perturbed once by a vector
  with a joint density, both simultaneous rules converge almost
  surely to a single Nash equilibrium. With payoffs evaluated
  against opponents' draws, there is a positive probability that
  strategies reach a mixed equilibrium after one round while no
  draw is a pure equilibrium. Our convergence theorem resolves
  the open question of \citet{anagnostides26rm} on alternating RM.
  We give negative answers for realized play \citep{marden07} and
  for simultaneous RM in congestion games with full expected
  payoffs \citep{kleinberg09}.
\end{abstract}

\section{Introduction}
\label{sec:intro}

In their ICLR paper, \citet[p.~1]{anagnostides26rm} write that
``whether regret matching converges to Nash equilibria in potential
games has been an open problem for two decades.'' Suppose everyone
receives the same payoff. Each player has just two actions and
knows the expected payoff of both. Can there be a fixed positive
gain available to some player in every round?

For each action, \emph{regret matching} (RM) records the cumulative
gain from always taking it. Players assign probabilities in
proportion to positive regrets and keep their strategies if
none is positive. RM retains negative regrets. RM$+$ resets
them to zero after each update, a step we call \emph{clipping}.
With \emph{simultaneous updates}, everyone responds to the same
profile. With \emph{alternating updates}, each player sees the
changes made earlier in the round.

The game solver CFR$+$ combines RM$+$ with alternating
updates \citep{tammelin14}. In the potential games studied
here, either change alone suffices to approach the Nash set.

\subsection{Our Results}

\begin{mainresult}
  In finite exact potential games with full expected payoffs and
  zero initial regrets, alternating RM and RM$+$ converge to a
  single Nash equilibrium. Let the Nash gap be the largest gain
  from switching. With simultaneous updates, the sum of squared
  gaps is finite for RM$+$. For RM the gap can stay bounded away
  from zero, even from uniform play in a common-payoff game
  with two actions per player.
\end{mainresult}

For the formal statement, see \cref{thm:order}.

In an \emph{exact potential game}, each unilateral gain equals
the change in the potential \citep{monderer96}. With two
players both orders give point convergence. Taking turns
then gives a geometric rate that can depend on the run.
With two actions each, a counterexample to convergence of
simultaneous RM needs at least four players (Appendix~\ref{app:binary}).

Draw one payoff constant per player and action from a joint
density, once and for all. Almost surely, both simultaneous
rules then converge to a single Nash equilibrium from every
initial profile.

\subsection{Why the Results Matter}

\citet[Section~5]{anagnostides26rm} ask whether alternating
RM converges. They show that under either order even two
players may need exponentially many rounds to approach
equilibrium (Theorem~4.4 and Corollary~4.5). We show that
the wait can be infinite under simultaneous RM.

\citet{kleinberg09} ask whether their results for Hedge in
congestion games extend to RM. Our example is an atomic
congestion game with nonnegative nondecreasing costs. With
full expected payoffs, even the best round can miss every
sufficiently accurate Nash equilibrium. Taking turns from
the same start gives a single Nash limit.

\citet[Section~3]{marden07} ask whether realized play converges to a
pure Nash equilibrium in weakly acyclic games when players evaluate
actions against their opponents' draws. In a two-player common-payoff
game, with positive probability the strategies stay at a mixed equilibrium
from round two on. One player takes a single action and the other mixes
equally between two. Against either draw the first player could have
gained one unit, with a different switch for each outcome.

\subsection{Limits of Existing Arguments and Related Literature}

A regret bound compares play with one fixed action in hindsight.
A different action can be profitable in each round. The question is
whether one finite game can sustain such a sequence of gains forever.

\citet[Sections~3--5]{anagnostides26ftrl} use auxiliary coordinates
whose current gradients can be positive while their cumulative gradients
stay negative. Their example for continuous-time follow the regularized
leader relies on a smooth, nonanalytic objective. They prove convergence
for analytic objectives with Euclidean regularization. In a finite game
the expected potential is a polynomial. Here the oscillations come
from the way RM retains negative regrets and uses them to decide
when an action returns to play.
Appendix~\ref{app:related} compares other update rules.

\subsection{Why the Results Are Unexpected}

Even in our counterexample the potential converges and the sum of
squared strategy changes is finite. This rules out cycling between
distinct profiles. There is also a limit to how long a profitable
action can go unused. An action with regret $-100$ can gain one unit
today and still get zero probability. If it keeps gaining a unit, it
must eventually enter play. How can the players keep changing which
action is profitable as their steps get smaller?

\subsection{Ideas of the Proofs}

\emph{From the history of play to profitable deviations.}
To construct a counterexample it suffices to track one probability.
Suppose that in the first $T$ rounds it spends a fixed positive
fraction of the time in each of two disjoint closed intervals, for
all large $T$. We can then construct a larger game in which some
player can gain at least a fixed positive amount in every round.
We need no lower bound on the gains in the original game.

The history \emph{concentrates at} $p$ if the mean squared distance
of the first $T$ mixed profiles from $p$ tends to zero along a sequence
$T\to\infty$. Write $G_t$ for the largest gain from switching in round
$t$. Consider all runs of simultaneous RM in finite exact potential
games from uniform play and zero regrets.

\begin{reduction}
  We have $\liminf_t G_t=0$ in all runs if and only if the history
  of each run concentrates at \emph{some} limit point. We have
  $G_t\to0$ in all runs if and only if the history of each run
  concentrates at \emph{every} limit point.
\end{reduction}

For the formal statement, see \cref{cor:history}.

The equivalences hold over the whole class of games. Each point
of concentration is a Nash equilibrium, since a profitable deviation
there would violate the regret guarantee along those horizons.
For the converse we change the game.

Suppose a run fails to concentrate at a limit point $p$. Give a new
player a second action whose gain at profile $x$ is
\[
                       \eta_p-\|x-p\|_2^2 .
\]
Since the history fails to concentrate at $p$, we can choose
$\eta_p>0$ so the action loses on average over the first $T$ rounds
for all large $T$. A sufficiently negative initial regret covers all
earlier gains. The player stays with her first action forever. Yet the
second action gains at least $\eta_p/2$ whenever the profile returns
near $p$. If the history concentrates nowhere, finitely many such
neighborhoods cover the strategy space. One player per neighborhood
then guarantees a profitable switch in every round.

The square poses a problem. Expected payoffs must be linear in each
player's probabilities. We run two copies of the game with profiles
$x$ and $y$ and add $\eta_p-\langle x-p,y-p\rangle$ to the common
payoff only when the new player takes her second action. The original
players face unchanged incentives, so $x=y$ throughout play. The
inner product gives the desired square.

\emph{Choosing initial regrets.}
When looking for counterexamples to either guarantee we may start
with arbitrary finite regrets and set strategies by the RM rule.
A larger common-payoff game can reproduce the failure from uniform
play and zero regrets. In our example two extra players induce the
prescribed regrets in two rounds and play fixed actions thereafter.

\emph{Encoding infinitely many choices in one initial regret.}
We now need a trajectory with the two time fractions above. We use
the size of a negative regret to determine how long an action stays
unused. When the regret turns positive, the simultaneous updates
amplify the small excess over zero every other round. The size of this
\emph{pulse} determines which way another player's probability moves.
It also determines how far below zero the first regret falls and hence
the wait until the next pulse.

For either direction we can increase or decrease the scale of the next
move. Each choice leaves an interval of initial regrets over which the
waiting time varies. We narrow it until the next pulse starts in the
same round throughout the interval.

The hard part is to show that even on this smaller interval, the
excess over zero, after rescaling, ranges over the full original
interval. We can then repeat the construction with all four choices
available. The nested closed intervals have a common point. That
one initial regret determines the entire sequence of pulses.

We set the scale so that between pulses $n$ and $n+1$ the probability
moves by order $1/n$. We reverse direction near $0.4$ and $0.6$. Since
the harmonic series diverges, the probability crosses between the two
sides infinitely often. A single visit could still account for almost
the entire history.

What matters for the reduction is time in rounds. The wait after
pulse $n$ grows as a fixed power of $n$. Together with the $1/n$
estimate, this ensures that a recent crossing takes up a fixed
fraction of the first $T$ rounds for every large $T$. The probability
is at most $0.45$ for a fixed positive fraction of those rounds and
at least $0.55$ for another. The history concentrates nowhere.

\emph{Implementing a polynomial in a finite game.}
Our construction uses a polynomial in six probabilities. Consider
one term, $x^2$. Give two players with action probabilities $x$ and
$y$ a common expected payoff of $2xy$. The first player's payoff
difference is $2y$, exactly the derivative of $x^2$ when $x=y$.

For any polynomial, give each variable a group of $d$ players
with two actions each, choosing $d$ at least as large as the highest
power of any variable. Replace $x^k$ by the average product of
probabilities over all sets of $k$ distinct players in its group.
Multiply the payoff by $d$. Starting with identical strategies and
regrets within each group, simultaneous updates preserve symmetry.
Each player's payoff difference equals the corresponding partial
derivative throughout play.

\emph{Controlling changes of support.}
With alternating RM, each player's gain from updating equals the
increase in potential. A difficulty arises when an action drops out
of play. Its payoff can be far below the player's average even if
her strategy barely changes. In sufficiently late rounds, for each
player who has acquired positive regret we restrict her old strategy
to actions used both before and after her update and renormalize.
If the potential increases by $h$ over the round, this restriction
moves the strategies by $O(\sqrt h)$. The key estimate is that it
changes the potential by only $O(h)$. For each departing action we
weight its payoff shortfall by its old probability. The sum is bounded
by a constant times the player's gain from updating.

This lets us apply a gradient inequality on the remaining face
\citep[Lemma~B.3]{anagnostides26ftrl}. The total distance traveled
is finite even if the sets of actions used change
infinitely often.
The same argument works if any subset of the players uses RM$+$,
which resets negative regrets to zero after each update.
\section{Model}\label{sec:model}

Each player updates once per round. We measure all gains
at the same profile between rounds.

Player $i$ chooses a distribution $x_i$ over $m_i$ actions in $A_i$.
On $\mathcal X=\prod_i\Delta(A_i)$ write $f_i,\Phi$ for expected
payoff and potential under independent draws. By linearity, exactness
on pure profiles gives the gain from switching to $a\in A_i$,
\begin{equation}\label{eq:gain}
 g_{ia}(x)=f_i(a,x_{-i})-f_i(x)=\Phi(a,x_{-i})-\Phi(x).
\end{equation}
Thus the common payoff $\Phi$ preserves all gains. Pure deviations
suffice by linearity, so the Nash gap $G(x)=\max_{i,a}g_{ia}(x)$
is at most $\eps$ exactly at $\eps$-Nash equilibria.

\textbf{Full feedback.}
Player $i$ observes all gains at $\zeta$. We call the value
stored for each action its \emph{score}. In RM this is the
cumulative external regret \citep[Eq.~(4.2)]{hart00}.
For scores $R_i$ with positive parts $Q_i=[R_i]_+$ the update
\citep[Algorithm~1]{anagnostides26rm} is
\begin{equation}\label{eq:rm}
 R_i'=R_i+g_i(\zeta),\quad Q_i'=[R_i']_+,\quad
 x_i'\propto Q_i'
\end{equation}
with $x_i'=x_i$ if $Q_i'=0$. Scores start at zero.
Other starts are consistent if $x_i\propto Q_i$ whenever $Q_i\ne0$.
RM$+$ clips each updated score at zero, storing $Q_i'$
in place of $R_i'$ \citep[Section~2]{tammelin14}.

Write $x^t$ for the profile after $t$ rounds and $G_t=G(x^t)$.
Simultaneous updates use $\zeta=x^t$. Alternating updates use the
latest profile in any order, which may vary by round.

\textbf{Realized play.}
In \cref{sec:sampled} players draw independently and add
$f_i(a,a^t_{-i})-f_i(a^t)$ for every $a$ at the joint draw $a^t$.
They use the same proportional rule but play uniformly when no
score is positive
\citep[Section~3]{marden07}. This still requires all counterfactual
payoffs against the draw. Algorithms~\ref{alg:full}
and~\ref{alg:sampled} in Appendix~\ref{app:extensions} give both rules.

\section{When Does the Order Matter?}\label{sec:order}

Only simultaneous RM, which keeps negative regrets, can
fail to approach the Nash set.

\begin{theorem}[Update order and clipping]\label{thm:order}
Consider finite exact potential games with full expected payoffs
and zero initial scores. Convergence guarantees hold from
any initial profile.

\par\noindent
{\normalfont
\begin{tabular*}{\linewidth}{@{\extracolsep{\fill}}lll@{}}
\toprule
Rule & Alternating & Simultaneous\\
\midrule
RM & Point convergence & $\inf_t G_t>0$ possible\\
RM$+$ & Point convergence & $\sum_t G_t^2<\infty$\\
\bottomrule
\end{tabular*}\par}

\textup{(i)} Alternating updates have finite path length and
converge to a single Nash equilibrium. Any subset of players
may use RM$+$ throughout. For a potential of degree at most
two, the distance to the limit and $G_t$ decay geometrically.

\textup{(ii)} Under simultaneous RM$+$ the squared Nash gaps
are summable. If $\Phi$ has degree at most two on $\mathcal X$,
both simultaneous rules converge to a single Nash equilibrium.

\textup{(iii)} In some fixed game with two actions per player
and a common payoff in $[0,1]$, simultaneous RM from uniform
play satisfies $\inf_{t\ge0}G_t>0$. This also occurs in an atomic
congestion game with nonnegative nondecreasing costs.

\textup{(iv)} Add a constant $\xi_{ia}$ to player $i$'s payoff
from action $a$. Draw all constants once from a joint density.
With probability one, both simultaneous rules converge to a
single Nash equilibrium of the perturbed game from every
initial profile.
\end{theorem}

In (ii), $G_t\to0$ implies approach to the Nash set by
compactness. For general simultaneous RM$+$ this does not
establish convergence to a single point. Part (iv) holds even for perturbations
supported in an arbitrarily small ball.

\citet[Corollary~3.10]{anagnostides26rm} give a hitting
bound for simultaneous RM$+$ in symmetric potential games.
On general products of simplices their Corollary~C.11
prescribes initial scores and their Theorem~3.12 skips
updates below a tolerance. Part (ii) bounds the whole
sequence for one run from zero with no skipped updates.
The bound can depend on the run.

\subsection{Bounds That Hold in Both Orders}\label{sec:bounds}

Write $r_i=\|Q_i\|$. At an update omit $i$ and put
$d=Q'-Q$, $w=x_i'-x_i$ and $J=\langle g_i(\zeta),w\rangle$.
Thus $J$ is the gain from updating against fixed opponents.
Primes denote updates and norms are Euclidean unless specified.

\begin{lemma}\label{lem:step}
In either order, for any fixed choice of RM or RM$+$ per player
and consistent finite scores, $r_i$ is nondecreasing and bounded,
the potential has finite total variation, and
$\sum_{t,i}(J_i+\|d_i\|^2+\|w_i\|^2)<\infty$, with the terms
taken at player $i$'s update in round $t$.
Any convergent run ends at a Nash equilibrium.
\end{lemma}

\textbf{Why the bounds hold.}
Writing $g=g_i(\zeta)$, we have $Q\cdot g=0$. Taking positive
parts gives
\begin{equation}\label{eq:step}
\begin{aligned}
 \|Q'\|_1J&=d\cdot g\ge\|d\|^2,\\
 (r')^2-r^2&\ge\|d\|^2,\qquad
 0\le r'-r\le\sqrt{m_i}\,J .
\end{aligned}
\end{equation}
For $Q'=0$ the player stays put. Otherwise normalization
gives, with $K_0=(1+\sqrt{\max_i m_i})^2$,
\begin{equation}\label{eq:motion}
 \|w\|^2\le K_0\|d\|^2/\|Q'\|_1^2\le K_0J/\|Q'\|_1 .
\end{equation}
Taking turns raises the potential by $\sum_i J_i$.
Moving together incurs an error of order $\sum_i\|w_i\|^2$.
For each player, while $r'$ is small we sum the first bound
in \cref{eq:motion} using the growth of $r^2$. Once $r'$ is
large the second bound absorbs her share of the error into
$J/2$. Appendix~\ref{app:step} gives the proof.

\textbf{What clipping buys.}
With RM$+$, $g_a>0$ implies $d_a=g_a$. Under simultaneous
updates all gains refer to $x^t$, so \cref{eq:step} gives
\begin{equation}\label{eq:syncplus}
 \sum_{t\ge0}G_t^2\le\sum_{t,i}\|d_i^t\|^2
 \le\sum_i\lim_t(r_i^t)^2<\infty .
\end{equation}
Under RM a positive gain can leave $d_a=0$. We exploit this
possibility in \cref{sec:history,sec:pulse,sec:realize}.

\subsection{Alternating Updates}\label{sec:alternating}

A step can both add and drop actions. On an entering action
a gain may first pay off a deficit. On a departing action its
magnitude can exceed the score lost. We estimate the gradient
on the actions used both before and after the step.

Fix players whose norms stay zero. Let $h_t$ be the potential
increase in round $t$ and $\ell$ the limiting value. Delete the
departing actions from $x^t$ and renormalize to obtain $y$
on the common face $\mathcal F$. Although the deleted mass
can be of order $\sqrt{h_t}$, the loss in accuracy in the
potential value is only of order $h_t$. Indeed, each deleted
probability times the magnitude of its gain is controlled by
$d_a g_a$ in \cref{eq:step}. On surviving actions $d_a=g_a$.
Thus
\begin{equation}\label{eq:face}
 |\Phi(y)-\Phi(x^t)|=O(h_t),\quad
 \|\nabla_{\mathcal F}\Phi(y)\|=O(\sqrt{h_t}).
\end{equation}
The facewise gradient inequality of
\citet[Lemma~B.3]{anagnostides26ftrl} now gives
$(\ell-\Phi(x^t))^\theta=O(\sqrt{h_t})$ for some
$\theta\in[1/2,1)$. Summing the resulting length bound
proves (i). See Appendix~\ref{app:alternating} for the proof
and Appendix~\ref{app:degree} for an explicit higher-degree rate.

\subsection{Which Simultaneous Runs Converge to a Point?}

At any limit point each player earns the same payoff on
all actions she uses. Under the perturbations in (iv), Sard's
theorem leaves only finitely many such points across all
support faces. Vanishing steps force convergence to one of
them. The exceptional set depends only on the game
(Appendix~\ref{app:generic}).

A quadratic potential can have a continuum of candidates.
If the run fails to converge, choose a limit point $p$ near
which all limit points have the same supports and zero-gain
sets. Let $y$ be a limit of first exits from a small ball about
$p$. Hessian symmetry keeps $(y-p)\cdot Q$ constant on each
late passage, yet normalization forces a strict increase in the
limit (Appendix~\ref{app:quadratic}).

\subsection{Can the Geometric Rate Be Uniform?}\label{sec:rates}

Consider $m_1\times m_2$ common-payoff matrices in $[0,1]$ with
$m_1,m_2\ge2$. Start uniformly with zero scores, row first in every
round. When both players use the same algorithm, let $L(T)$ and
$S(T)$ be the suprema of $G_T$ and $\sum_{t=1}^T G_t^2$ over
these matrices, respectively.

\begin{proposition}\label{prop:rates}
For both RM and RM$+$, $L(T)=\Theta(1/T)$ on $2\times2$
matrices and $\Theta(1)$ in every other dimension. For RM$+$,
$S(T)=\Theta(1)$ in all dimensions. For RM, $S(T)=\Theta(1)$
on $2\times2$ matrices and $\Theta(T)$ otherwise.
\end{proposition}

With one extra action, for every $T\ge97$ each rule admits
a matrix with $G_T\ge1/128$. A slowly changing row mixture
eventually favors a new column. Switching to it gives the row
player a reason to move faster. Either way someone can gain.
For RM the bound holds throughout the last $\lceil T/108\rceil$
rounds. For RM$+$ we have $S(T)\le\max(m_1,m_2)$. The proof in
Appendix~\ref{app:rates} varies the matrix with $T$.
\Cref{fig:late} compares the rules on one fixed matrix.

\begin{figure}[t]
\centering
\includegraphics[width=\linewidth]{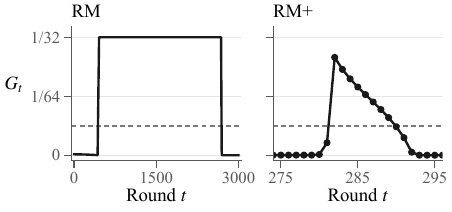}
\caption{A late increase in the Nash gap on the same $2\times3$
game. After one round both rules have $G_1=1/4096$.
In 3,000 rounds, $G_t\ge1/128$ (dashed) for 2,257 consecutive
rounds under RM and eight under RM$+$. The right panel
enlarges rounds 274--296. See Appendix~\ref{app:rates}.}
\label{fig:late}
\end{figure}

\section{What the History Must Reveal}\label{sec:history}

\subsection{Starting from Uniform Play}\label{sec:start}

\begin{lemma}\label{lem:start}
For simultaneous RM in a finite exact potential game with consistent
finite scores, a larger common-payoff game starting uniformly with
zero scores can reproduce a tail of the sequence of gaps exactly.
If each player has two actions and at least one positive score initially,
two additional binary players suffice to reproduce the entire
sequence after two rounds, with positive gaps in both initial rounds.
\end{lemma}
Two extra players change the payoff differences twice and then
play fixed actions. The first round selects a pure action for
each player. The second sets the scores of all other actions.
We give the construction, including the case of players who
never acquire a positive score, in Appendix~\ref{app:start}.

\subsection{Concentration at Limit Points}

A history concentrates at $p$ if
\[
 \mathcal D(p):=\liminf_{T\to\infty} T^{-1}
             \sum_{t<T}\|x^t-p\|^2=0 .
\]
For example, if a probability lies below $0.45$ and above $0.55$
on separate fixed fractions of every long prefix, one side stays
at least $0.05$ from any proposed coordinate of $p$.

\begin{theorem}[From a history to profitable deviations]\label{thm:history}
Fix a simultaneous RM run with consistent finite scores in
a finite exact potential game.

\textup{(i)} If $\mathcal D(p)=0$, then $p$ is a Nash equilibrium.

\textup{(ii)} For any nonempty finite set $P$ of profiles and
numbers $0<\eta_p<\mathcal D(p)$ for $p\in P$, there is a
finite common-payoff game whose simultaneous RM run from
uniform play and zero scores satisfies, for some integers $s,t\ge0$
and all integers $j\ge0$,
\begin{equation}\label{eq:transfer}
 \widetilde G_{s+j}\ge
 \max_{p\in P}\{\eta_p-\|x^{t+j}-p\|^2\}.
\end{equation}
Here $\widetilde G$ is the Nash gap in the new game.
\end{theorem}

\begin{proof}
For (i), we average each gain along the concentrating
prefixes. By Lipschitz continuity and Cauchy--Schwarz the
averages tend to the gains at $p$. Every cumulative gain is bounded above by
\cref{lem:step,eq:rm}. Thus no gain at $p$ is positive.

For (ii), run two copies with profiles $x,y$. For each center
$p$ add a binary player choosing action $1$ with probability
$w_p$. Give everyone the sum of the two potentials plus the
sum over $p$ of
\begin{equation}\label{eq:observer}
 w_p H_p(x,y),\qquad H_p(x,y)=\eta_p-\langle x-p,y-p\rangle .
\end{equation}
Two copies make this expression affine in each player.
On identical copies the prefix sums of $H_p$ tend to $-\infty$
since $\eta_p<\mathcal D(p)$. Let $B_p$ bound these sums
including the empty one. Start the new player with scores
$(1,-1-B_p)$. Inductively $w_p=0$ forever, so the copies
follow the original run and the deviation to action $1$ earns
$H_p(x,x)$. Taking the best such deviation gives the bound at
every round of this construction. \Cref{lem:start} reproduces
a tail of these gaps from uniform play and zero scores.
\end{proof}

\begin{corollary}\label{cor:history}
Across finite exact potential games, consider all simultaneous
RM runs from uniform play and zero scores. All have
$\liminf_t G_t=0$ if and only if each history concentrates at
some limit point. All have $G_t\to0$ if and only if each
history concentrates at every limit point.
\end{corollary}
\begin{proof}
Part (i) of \cref{thm:history} and compactness give both
sufficient conditions. For necessity we apply part (ii).
One center at a limit point
with $\mathcal D(p)>0$ gives gaps above $\eta_p/2$ infinitely
often. If every limit point has positive $\mathcal D$, cover
the limit set by finitely many balls of radii $\sqrt{\eta_p/2}$
about such centers. All late iterates lie in this union.
Then \cref{eq:transfer} gives $\widetilde G_{s+j}\ge\min_{p\in P}\eta_p/2>0$
for all large $j$.
\end{proof}

\section{A Probability That Keeps Returning}\label{sec:pulse}

For \cref{thm:history} we need a history that concentrates
nowhere. We generate one with a polynomial in six probabilities.

\subsection{A Polynomial as a Common Payoff}

Write $\Delta$ for new minus old. For one binary player let $y$ be the probability of action $1$,
$b_0,b_1$ the scores of $0,1$, and $D$ the payoff of $1$ minus that
of $0$. Then \cref{eq:rm} becomes
\begin{equation}\label{eq:binary}
 b_0'=b_0-yD,\qquad b_1'=b_1+(1-y)D .
\end{equation}
When both scores stay positive, normalizing gives, with
$\mathcal N(y)=y^2+(1-y)^2$,
\begin{equation}\label{eq:interior}
\begin{aligned}
 \Delta y&=\lambda(y,r,D)D,\quad
 (r')^2=r^2+\mathcal N(y)D^2,\\
 \lambda(y,r,D)&=\frac{\mathcal N(y)}
 {r/\sqrt{\mathcal N(y)}+(1-2y)D}.
\end{aligned}
\end{equation}

A game's expected payoff is affine in each probability. To
implement powers we let several players move together.

\begin{lemma}[Polynomial realization]\label{lem:copies}
For any polynomial $F$ in probabilities $y_j$, the simultaneous
updates \eqref{eq:binary} with $D_j=\partial_j F$ are realized
by a finite binary common-payoff game.
\end{lemma}
\begin{proof}
We give each variable $d$ copies, where $d\ge1$ bounds its degree
in every monomial. Replace $y_j^k$ by the mean
product over all $k$-subsets of its copies. Multiply the resulting
multiaffine function by $d$ and use its vertex values as payoffs.
On the diagonal it equals $dF$. The $d$ partials in group $j$
are equal and sum to $d\partial_j F$. Each partial is a pure
payoff difference. Equal initial scores and strategies within
each group stay equal by simultaneous updating.
\end{proof}

\subsection{Four Possible Directions}\label{sec:field}

Four interior probabilities are $1/2$ plus the coordinates
$v,u,x_1,x_2$. The position $X=(x_1,x_2)/v^8$ determines the
directions of $u$ and its scale $v>0$. Of the two remaining
probabilities, $q$ moves $X$ and $z$ tracks $v^4$.
The four norms start at $r_*=1/(2\sqrt2)$, so
$\lambda(1/2,r_*,0)=1$. The probabilities $q,z$ have score pairs $(b_q,U),(b_z,Z)$ with $b_q=b_z=1$ initially.
In particular $q=[U]_+/(b_q+[U]_+)$ while $b_q>0$.

Set $P(v)=v^4$ and $h(v)=Hv^{m+2}$ for a large constant $H$.
Fix $\gamma=19/10$, $\kappa=\gamma-1$ and $B=\sqrt{119/11}$.
With $A(X,u)=A_0(X)+uA_1(X)$ we use
\begin{equation}\label{eq:poly}
\begin{aligned}
 F={}&v^m A(X,u)+h(v)q+(x_1-9/2)q^2\\
    &-\tfrac\gamma2(z-P)^2-Bq(z-P).
\end{aligned}
\end{equation}
To make $F$ polynomial we choose an integer $m>32$ exceeding
eight times the degree of each of $A_0,A_1$.
Write $A_X=\nabla_X A$, $K=mA-8X\cdot A_X$ and let $e_1$
be the first coordinate vector. The field is
\begin{equation}\label{eq:field}
\begin{aligned}
 D_x&=v^{m-8}A_X+q^2e_1,\quad D_u=v^m A_1,\\
 D_v&=v^{m-1}K+q\partial_v h+\partial_v P\,(\gamma(z-P)+Bq),\\
 D_q&=h+(2x_1-9)q-B(z-P),\\
 D_z&=-\gamma(z-P)-Bq .
\end{aligned}
\end{equation}
Here $D_x$ groups the differences for the two interior coordinates
$x_1,x_2$. The term $q^2 e_1$ moves $X$ to the right. Where
it lands will select the signs of $K$ and $A_1$.

Assign the four pairs $(\sigma_i,\tau_i)\in\{-1,1\}^2$ to centers
$C_i=(0,i)$, $1\le i\le4$. Label the grid points
$L_j=\exp(j/1000)\in[3/200,1/2]$, $j$ integral, cyclically
by these four indices. We need disjoint compact regions around the
centers. In region $i$, uniformly for $|u|\le1/4$, require
\begin{equation}\label{eq:basins}
\begin{aligned}
 \Psi_i&=\sigma_i+\tau_i u-A(X,u)
 \asymp |X-C_i|^2\asymp |A_X|^2,\\
 |A_1-\tau_i|&\le C \Psi_i .
\end{aligned}
\end{equation}
We require $\Psi_i>3/4$ on its boundary, a negative definite
$X$-Hessian of $A$ near $C_i$, and $\Psi_i<1/8$ in neighborhoods
of every $C_l+L_je_1$ labeled $i$.

We map these finitely many points into four disks, put a
quadratic potential in each disk, then approximate by a
polynomial while preserving the center values and gradients
(Appendix~\ref{app:regions}).

\begin{figure*}[t]
\centering
\includegraphics[width=\textwidth]{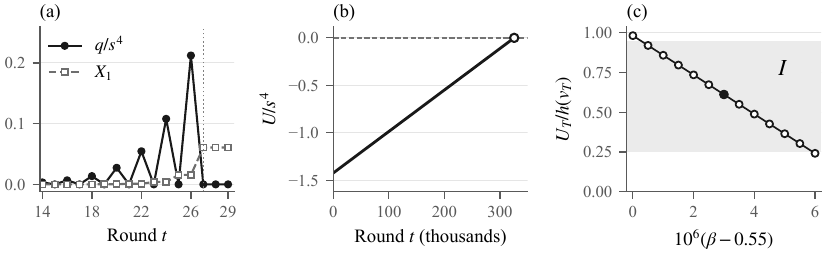}
\caption{One pulse and return in a single quadratic region of
\cref{eq:poly}. (a) The positive peaks of $q$ grow every two rounds, moving $X_1$
to the right until $Z$ turns negative at round 27 (dotted).
(b) From round 200 onward the deficit in $U$ shrinks until
$U$ turns positive at $T=325{,}733$. (c) For all 13 inputs, $U$ first becomes
positive again after truncation at the same round $T$. The sampled values
of $U_T/h(v_T)$ span the shaded interval $I$. The filled dot gives the run in (a) and (b).
Appendix~\ref{app:parameters} gives the numerical parameters.
\Cref{lem:return} proves the four-region result.}
\label{fig:pulse}
\end{figure*}

\subsection{A Return with All Four Choices Available}\label{sec:return}

A pulse is the short sequence of alternating positive and negative
values of $U$ before a long wait at $q=0$. To iterate the
construction we need all four choices again at a common time.
We track a curve of states at the same integer time. Its parameter
$\beta$ records the excess of $U$ above zero in units of $h(v)$.
Let $s$ be $v$ at the midpoint of $I=[1/4,19/20]$ and put
\[
\begin{aligned}
 p_0&=s^4,\quad \nu=s^{m-2},\quad\delta=s^{m-16},
 \quad h_0=Hp_0\nu,\\
 V&=v/s,\qquad W=-B(Z-b_z P/(1-P)),\\
 S&=(V,u,r_v,r_u,r_{x_1},r_{x_2},b_q,b_z).
\end{aligned}
\]
An incoming $C^1$ curve on $I$ has $|X-C_l|\le s$ for one
center, $|u|\le1/5$, and the norms and first scores in $S$
within $\epsilon_0$ of their initial values. It satisfies
\begin{equation}\label{eq:incoming}
\begin{aligned}
 U&=\beta h(v),\quad |W|+|W_\beta|\le C_*p_0\nu,\\
 |S_\beta|+|X_\beta|&\le s .
\end{aligned}
\end{equation}
In particular $V=1+O(s)$. Constants in $\asymp$ are uniform in
the chosen curve, $H$ and small $s$. Small-order errors take
$s\downarrow0$ at fixed $H$. A $C^1$ estimate includes the
derivative in $\beta$.

\begin{lemma}[Return]\label{lem:return}
Choose $\epsilon_0$ sufficiently small, then $C_*$ and $H$
sufficiently large, in that order. For small $s$ and each
label $i$, a closed subinterval of any incoming curve returns
near $C_i$ after a common integer number $T$ of updates. The
new $\beta$ maps the interval diffeomorphically onto $I$ and
restores \cref{eq:incoming} at the new midpoint scale. With
$\Delta$ denoting endpoint changes,
\begin{equation}\label{eq:return}
 T\asymp\frac1{H\nu},\quad
 \sigma_i\Delta v\asymp\frac{s}{H},\quad
 \tau_i\Delta u\asymp\frac{s^2}{H}.
\end{equation}
Throughout the segment $|V-1|\le C/H+o(1)$ and $u$ stays
within $Cs^2/H$ of its start. The norms and first scores in
$S$ vary in total by $O(s^8|\log s|)$. These estimates hold up
to the first exit from $|u|\le1/4$ or the doubled norm and score
tolerances. We check the entry bounds on $u$, norms and scores
separately when iterating.
\end{lemma}

\textbf{How the return works.}
We give the argument here and prove the estimates in
Appendix~\ref{app:return}. Appendix~\ref{app:parameters}
explains the constants and their order of choice.
\Cref{fig:pulse} illustrates one return. During amplification $Z$ is positive
and $U$ changes sign every step. The linear part of the two-step update expands
one direction by a factor close to two. Consequently the last
few positive values of $U$ account for almost all of $\sum q^2$.
The term $q^2 e_1$ in \cref{eq:field} moves $X$ into a region
whose label fixes the two directions in \cref{eq:return}.

The pulse ends when $Z$ first turns negative. One step with
$q=z=0$ leaves $U$ negative as well. Its deficit determines
how long $q$ will stay zero. During this wait $z$ returns to
$P(v)$ and $X$ approaches the chosen center. The key separation
is $\nu/\delta=s^{14}$. The time needed for attraction is a
vanishing fraction of the time needed to repay the deficit.

We keep the label fixed and vary the pulse amplitude. Its square
determines the displacement, but the deficit varies linearly
with the amplitude to leading order. Hence one interval of
amplitudes sends $X$ to the same region while giving different
waiting times. At a common integer time the score crosses zero
as we vary the input. Restricting to the first positive step and
dividing by $h(v)$ recovers all of $I$. The slope has magnitude of order
$1/(H\nu)$, so the other coordinates vary little in the new
parameter. This last estimate lets us repeat the choice.

\subsection{One Initial State for Infinitely Many Returns}
\label{sec:nesting}

We use the two signs to control the speed and force reversals.

\begin{lemma}\label{lem:travel}
For some initial scores with every first score positive there is a
$\rho>0$ such that $u\ge1/20$ and $u\le-1/20$ each hold for
at least $\rho T$ of the first $T$ steps, for all large $T$.
\end{lemma}

We choose the sign of $\Delta v$ at each return to keep
$v$ within a factor of two of $(N+n)^{-1/2}$ at return $n$.
We reverse the sign of $\Delta u$ each time $u$ reaches the
opposite threshold $\pm1/10$. Each choice restricts the
original parameter to a closed interval by \cref{lem:return}.
These intervals are nested, so one initial score suffices.

The displacement per return is of order $1/(N+n)$, so each
crossing finishes and takes a number of returns comparable
to $N+n$. Return times grow as a fixed power of $N+n$.
Thus the last completed crossing accounts for a fixed fraction
of the elapsed rounds, with a fixed fraction on each side.
Appendix~\ref{app:travel} proves these bounds.

\section{A Profitable Deviation in Every Round}\label{sec:realize}

\begin{proof}[Proof of \cref{thm:order}, part (iii)]
We apply the covering argument of \cref{thm:history} to the
single coordinate $u$.
Set $\eta=\rho(1/20)^2/2$ with $\rho$ from \cref{lem:travel}.
Take a finite grid $p_j$ on $[-1/2,1/2]$ of covering radius
below $\sqrt{\eta/2}$. Add $\sum_j w_j(\eta-(u-p_j)^2)$ to
\cref{eq:poly}, where $w_j$ is the probability that new player $j$
chooses action $1$. For $p_j\ge0$ the negative
side of \cref{lem:travel} bounds the long-prefix average of the
coefficient by $-\eta$. For $p_j<0$ use the positive side.
As in \cref{eq:observer}, bound each coefficient's prefix sums by
$B_j$ and use scores $(1,-1-B_j)$ to keep $w_j=0$ forever.
The nearest center offers a gain above $\eta/2$ at every step.

Algorithm~\ref{alg:game} applies \cref{lem:copies,lem:start}.
Both preliminary gaps are positive. From zero scores, rescaling
the payoffs affinely to $[0,1]$ preserves play and scales all gains
by the same positive factor.

For a congestion game \citep{rosenthal73}, give each pure
profile $a$ one resource. Player $i$ uses it exactly when she
chooses $a_i$. It costs zero unless everyone
uses it, then $1-\Phi(a)$. At each profile only its own resource
is fully used. Every player's negative total cost is therefore
$\Phi(a)-1$, preserving all gains.
\end{proof}

\section{When Players Draw Actions}\label{sec:sampled}

We now evaluate the draws themselves (\cref{sec:model}).
The mixed strategies can be in Nash equilibrium even when
every realized profile admits a profitable switch.

\begin{proposition}\label{prop:draw}
In a two-player common-payoff game with all pure equilibria strict,
uniform play and zero scores give probability at least $49/1296$
that the strategies stay at a mixed Nash equilibrium from round
two on while every draw admits a gain of one.
\end{proposition}
Thus the failure probability exceeds three percent.
\begin{proof}
We make two deviations profitable against opposite draws and
unprofitable on average. Use the common payoff
\[
\begin{array}{c|rrrr}
 & C&D&E&X\\ \hline
 A&0&0&-1&-5\\
 B&1&-15&-5&-4\\
 B'&-15&1&-5&-4\\
 F&-1&-1&-2&-3
\end{array}
\]
The only pure equilibria $(B,C),(B',D)$ are strict. The game
is weakly acyclic since every maximal path of strict improvements
increases the common payoff and ends at equilibrium.

With probability $1/16$ the first draw is $(F,E)$, itself
profitable to leave. It gives scores $(1,-3,-3,0)$ and
$(1,1,0,-1)$. Until $B$ or $B'$ gets a positive score, the row
player uses $A$ and the column player mixes equally over $C,D$.
The used scores stay fixed and all other unused scores weakly
decrease. This mixture is Nash because $A$ strictly maximizes
expected payoff and both columns are optimal against $A$.

Using the same fair coins, we couple the two scores until exit
to walks from $-3$ with increments $1,-15$ assigned in opposite
orders. For either walk $S$, $(3/2)^S$ is a supermartingale since
$(3/2+(2/3)^{15})/2<1$. Optional stopping at the first hit of
one capped at $T$, then $T\to\infty$, bounds the hitting
probability by $(2/3)^4$. Including the first draw, a union bound gives
$\tfrac1{16}(1-2(2/3)^4)=49/1296$.
Switching to $B$ against $C$ or $B'$ against $D$ earns one.
\end{proof}

\section{Discussion}\label{sec:discussion}

In potential games, mirror descent with suitable regularizers
reaches an $\eps$-Nash equilibrium in $O(1/\eps^2)$ rounds
\citep[Theorem~4.7]{anagnostides22md}. In congestion games,
Hedge with a large fixed step can approach a two-cycle
\citep[Theorem~4.1]{palaiopanos17}. In our example the steps
vanish by \cref{lem:step}, ruling out such a cycle.

\citet[Theorem~3.1]{farina23} show that adversarial losses can
make RM$+$ unstable. \citet[Section~8]{nguyen26} separate the
two update orders in a two-player zero-sum game for RM$+$
with a half-weight prediction. Both rules converge in either order for
two-player potential games.

\textbf{How special is the failure?}
Convergence holds almost surely for arbitrarily small action
offsets or common payoff tables drawn with a joint density
(\cref{thm:order}(iv) and Appendix~\ref{app:tensor}).
The argument leaves open random perturbations that
preserve identical copies.
With two actions each, at least four players are necessary
(Appendix~\ref{app:binary}). Our construction uses $d(6+k)+2$
for $k$ grid points in \cref{sec:realize} and $d$ copies per
variable. We do not know the minimum.

For alternating RM$+$ in potential games,
\citet[Theorem~C.7]{anagnostides26rm} bound the time to reach
an $\eps$-equilibrium for payoffs in $[0,1]$ when every player
has a positive gap at her first update. \Cref{prop:rates}
shows how a large gap can arise later.
For ordinary RM, what upper bound on the first visit time
matches their two-player lower bounds (Theorem~4.4 and
Corollary~4.5)?

\clearpage
\section*{AI Use Statement}

We used Codex and Claude Code to help find examples, develop and
review mathematical arguments, draft and edit the manuscript,
check related work, and write the scripts described below.

For \cref{fig:pulse}, we simulated one pulse in a single quadratic
region. For all 13 inputs, $Z$ turned negative at round 27 and $U$
next became positive at round $325{,}733$. Repeating the calculation
for the middle input with 38-digit decimal arithmetic gave the same
two times. The proof of \cref{lem:return} is independent of this
experiment.

We checked 20 algebraic identities in the construction with SymPy.
We used Z3 and cvc5, two satisfiability modulo theories (SMT)
solvers, to check the coordinate inequalities in \cref{lem:step}
in all four sign cases and five bounds on positions and scales in
\cref{lem:travel}. In all nine cases, both solvers ruled out
violations under the stated hypotheses. The code for these checks
and both figures is deterministic and runs without a language model.
We provide the code, solver inputs, and a replay script for review
in \texttt{supplementary\_material.zip}.

As authors, we contributed to developing the research ideas and
proof strategies, drafting the manuscript, and checking the
correctness of the arguments and results. We take full
responsibility for the content of this paper.

\section*{Impact Statement}

In applications where participants share an objective, a designer
may have a choice between updating all decisions at once and letting
participants observe earlier revisions. The results identify a risk
of the first choice even when every action's expected payoff is
known. The distinction between strategies and realized actions also
matters when a system is evaluated on the actions it implements.

\bibliography{references}
\bibliographystyle{icml2027}

\clearpage
\appendix
\onecolumn
\section{Omitted Proofs}\label{app:proofs}
\subsection{Bounds on Scores and Movements}\label{app:step}

\begin{proof}[Proof of \cref{lem:step}]
We control each player's contribution to the error in the potential
separately. A player can stay below the threshold used below forever.
The growth of her squared norm then pays for all her squared moves.

\emph{One update.}
For RM let $R$ be the signed scores before the update. For RM$+$ use
$R=Q$ throughout, taking positive parts at initialization as well.
In either case $Q=[R]_+$ and $Q'=[R+g]_+$.
The scores are consistent with $x_i$ and $x_i\cdot g=0$, so $Q\cdot g=0$.
The positive part is nondecreasing and $1$-Lipschitz in each coordinate.
Hence $d_ag_a\ge d_a^2$. On $\{Q_a>0\}$ we have $d_a\ge g_a$,
whereas on $\{Q'_a>0\}$ we have $d_a\le g_a$. It follows that
\[
 Q\cdot d\ge0,\qquad (r')^2-r^2\ge\|d\|^2,\qquad
 r'(r'-r)\le Q'\cdot d\le Q'\cdot g=d\cdot g .
\]
If $Q'=0$ then $Q=0$ and the player stays put, so $d=w=0$ and $J=0$.
Otherwise $Q'\cdot g=\|Q'\|_1J$ by normalization. Since
$\|Q'\|_1\le\sqrt{m_i}\,r'$, this proves \cref{eq:step}.
The identity $\|Q'\|_1w=d-x_i\sum_a d_a$ holds even when $Q=0$.
Cauchy--Schwarz and $\|x_i\|\le1$ give \cref{eq:motion}.

\emph{One round.}
Let $L$ bound the operator norm of the Hessian on $\mathcal X$.
In alternating play each $J_i^t$ is the exact increment of $\Phi$
at that player's update by \cref{eq:gain}. In simultaneous play all
players use $x^t$, and $\sum_i J_i^t$ is the first-order change in
$\Phi$ because each $w_i^t$ sums to zero. Taylor's theorem gives,
in either order,
\begin{equation}\label{eq:rounderror}
 \left|\Phi(x^{t+1})-\Phi(x^t)-\sum_i J_i^t\right|
 \le \tfrac L2\sum_i\|w_i^t\|^2 .
\end{equation}

\emph{Two ranges of the norm.}
Set $b=1+LK_0$. On updates with $r_i^{t+1}\ge b$,
\cref{eq:motion} makes $L\|w_i^t\|^2/2\le J_i^t/2$.
For each player the other updates form a prefix by monotonicity.
If there is a positive post-update norm on the prefix, denote its
first such value by $\underline r_i$. All earlier moves vanish.
On any finite prefix of these updates, summing \cref{eq:motion}
and telescoping in \cref{eq:step} give
\[
 \sum_{t:\,r_i^{t+1}<b}\|w_i^t\|^2
 \le \frac{K_0}{\underline r_i^2}
       \sum_{t:\,r_i^{t+1}<b}\|d_i^t\|^2
 \le\frac{K_0 b^2}{\underline r_i^2}.
\]
For an infinite prefix take the limit of the finite sums.
If no such norm exists the left side is zero. Let $D$ be the finite
sum of these squared moves over all players. Summing
\cref{eq:rounderror} up to any horizon $T$ now gives
\[
 \tfrac12\sum_{t<T,i}J_i^t\le
 \Phi(x^T)-\Phi(x^0)+LD/2\le\max\Phi-\min\Phi+LD/2 .
\]
The gains are nonnegative, so they are summable.
Equation~\eqref{eq:step} bounds every $r_i$ and then the sum of
squared changes in $Q_i$. For $r_i^{t+1}\ge b$ the squared moves
are summable by the second bound in \cref{eq:motion}.
Equation~\eqref{eq:rounderror} now gives finite total variation.

If $x^t$ converges, the vanishing moves give the same limit for all
within-round profiles. A profitable deviation there would add at
least a fixed positive amount to one score at every sufficiently
late update. Even from a negative score, this contradicts boundedness
of the positive parts.
\end{proof}

\subsection{Finite Length under Alternating Updates}\label{app:alternating}

\begin{proof}[Proof of \cref{thm:order}(i)]
A departing action can have a large negative gain. Its lost score
controls the cost of deleting it. We use that estimate before
applying the gradient inequality on the common face.

\emph{Reduction to players with positive scores.}
Fix at their initial strategies the players whose positive scores
stay zero. If this leaves no players, the path is constant and
\cref{lem:step} applies. Otherwise, after the last first activation,
each remaining $\|Q_i^t\|_1$ is bounded above and away from zero by
\cref{lem:step}. Work on their product of simplices with the other
strategies fixed. The restricted potential is still polynomial.
The increases $h_t=\sum_i J_i^t$ are nonnegative and summable.
Write $\ell=\lim_t\Phi(x^t)$. By \cref{eq:step,eq:motion},
\[
 \sum_i(\|d_i^t\|+\|w_i^t\|)\le C\sqrt{h_t}.
\]
In particular every profile $\zeta_i$ seen in round $t$ lies within
$C\sqrt{h_t}$ of $x^t$, uniformly over the order of play.

\emph{Deleting the departing actions.}
Suppress $t$ on the scores. Set $D_i=\supp x_i^t\setminus\supp x_i^{t+1}$
and $\alpha_i=\sum_{a\in D_i}x_{ia}^t$. On $D_i$ we have $d_{ia}=-Q_{ia}$,
so $\alpha_i\le\sqrt{m_i}\|d_i\|/\|Q_i\|_1=O(\sqrt{h_t})$.
Eventually every $\alpha_i<1/2$. Delete the actions in $D_i$ from
$x_i^t$ and divide the remaining probabilities by $1-\alpha_i$ to
obtain $y_i$. This gives $\|y_i-x_i^t\|_1=2\alpha_i$.
Player $i$ has yet to move at $\zeta_i$, so $x_i^t\cdot g_i(\zeta_i)=0$.
Consequently
\begin{equation}\label{eq:deletion}
 \langle g_i(\zeta_i),y_i-x_i^t\rangle
 =\frac{\sum_{a\in D_i}d_{ia}g_{ia}(\zeta_i)}
        {\|Q_i\|_1(1-\alpha_i)}
 \le \frac{\|Q_i'\|_1J_i^t}{\|Q_i\|_1(1-\alpha_i)}=O(J_i^t).
\end{equation}
The numerator is a partial sum of nonnegative terms in \cref{eq:step}.
Replacing $g_i(\zeta_i)$ by $g_i(x^t)$ costs $O(h_t)$ by Lipschitz
continuity and the two displacement bounds. Since the displacement
sums to zero within each block, the resulting inner products sum to
$\nabla\Phi(x^t)\cdot(y-x^t)$. The Taylor remainder is $O(h_t)$, giving the first
bound in \cref{eq:face}.

\emph{The common face.}
Let $\mathcal F=\prod_i\Delta(\supp y_i)$ in the reduced product.
Every action of this face has strictly positive scores at both ends
of its update. Hence $g_{ia}(\zeta_i)=d_{ia}$ there, including for RM.
Projection onto the tangent space of $\mathcal F$ discards unused
coordinates and removes a constant within each remaining block.
It therefore removes the payoff baseline in \cref{eq:gain}.
Moving each gradient from $\zeta_i$ to $y$ costs $O(\sqrt{h_t})$.
Together with $\|d_i\|=O(\sqrt{h_t})$, this gives the second
bound in \cref{eq:face}.

\emph{Length and rate.}
The reduced domain is a compact polytope and its potential is
analytic on a neighborhood. Thus \citet[Lemma~B.3]{anagnostides26ftrl}
gives $|\Phi(y)-\ell|^\theta\le C\|\nabla_{\mathcal F}\Phi(y)\|$
uniformly over faces near level $\ell$. We may increase $\theta$
to at least $1/2$ and still take $\theta<1$. The value estimate
puts $y$ in this range eventually. For $E_t=\ell-\Phi(x^t)$,
\cref{eq:face} gives
\[
 E_t^\theta\le |\ell-\Phi(y)|^\theta+|\Phi(y)-\Phi(x^t)|^\theta
 \le C(\sqrt{h_t}+h_t^\theta)\le C'\sqrt{h_t}.
\]
If $E_t=0$ then all later gains vanish, so no player moves by
\cref{eq:step,eq:motion}. Otherwise concavity gives
$E_t^{1-\theta}-E_{t+1}^{1-\theta}
\ge (1-\theta)h_t E_t^{-\theta}\ge c\sqrt{h_t}$.
Summing, including the case of a finite first zero, yields
\begin{equation}\label{eq:length}
 \sum_{j\ge t}\sum_i\|w_i^j\|\le C\sum_{j\ge t}\sqrt{h_j}
 \le C' E_t^{1-\theta}.
\end{equation}
The full path has finite length and converges to a Nash equilibrium
$x^*$ by \cref{lem:step}.

For degree at most two we can take $\theta=1/2$. On a face with a
critical point of value $\ell$, let $B_0$ be the Hessian in orthonormal
affine coordinates centered at that point. If $B_0=0$ the restriction
is constant. Otherwise diagonalization gives
$2\mu|\Phi(y)-\ell|\le\|\nabla_{\mathcal F}\Phi(y)\|^2$ for the
least nonzero absolute eigenvalue $\mu$ of $B_0$. On every other
closed face either the level is absent or the projected gradient
is bounded away from zero near it by compactness. There are finitely
many faces. Hence $h_t\ge c E_t$ eventually for some $0<c<1$.
By \cref{eq:length} and Lipschitz continuity of $G$,
$\|x^t-x^*\|+G_t\le C\rho^t$ for some $0<\rho<1$.
\end{proof}

\subsection{Simultaneous Updates and Quadratic Potentials}\label{app:quadratic}

\begin{proof}[Proof of \cref{thm:order}(ii)]
For RM$+$ the stored scores are nonnegative. Every positive gain
therefore appears in full in $d_i^t$, even on an unused action.
Taking the largest gain at $x^t$ and telescoping
$(r_i^{t+1})^2-(r_i^t)^2\ge\|d_i^t\|^2$ proves
\cref{eq:syncplus} by \cref{lem:step}. The same argument works for
nonzero consistent scores with the initial squared norms subtracted
from the bound.

We now prove point convergence for a quadratic potential. The argument
allows either rule for each player. Fix the players who never attain
a positive norm and omit them from the notation. If no players remain,
apply \cref{lem:step} to the constant run. For each remaining player
$r_i^t\to\rho_i>0$, and eventually $Q_i^t=r_i^t x_i^t/\|x_i^t\|$.
Thus on any subsequence with $x^t\to p$,
\[
 Q_i^t\to Q_i(p):=\rho_i p_i/\|p_i\| .
\]

\emph{Supports near a limit point.}
For each limit point $p$ put $I_i(p)=\supp p_i$ and
$N_i(p)=\{a:g_{ia}(p)=0\}$. Every action in $I_i(p)$ has a
positive score bounded away from zero along this subsequence.
Since $d_i^t\to0$, that score is positive after the update too.
Thus $g_{ia}(x^t)=d_{ia}^t\to0$ on these actions. Thus
$I_i(p)\subseteq N_i(p)$ for potentials of any degree.

Choose $p$ maximizing $\sum_i(|I_i(p)|-|N_i(p)|)$ over the limit
set. Write $I_i,N_i$ for its sets. For nearby limit points each
support contains $I_i$ and each zero-gain set is contained in
$N_i$, by continuity. Maximality forces equality throughout.
We claim that on every sufficiently late visit to a small ball
about $p$,
\begin{equation}\label{eq:localsets}
 I_i\subseteq\supp x_i^t\subseteq N_i .
\end{equation}
The first inclusion follows from strict positivity at $p$.
Shrink the ball so gains outside $N_i$ keep their signs and
are bounded away from zero even on a ball of twice the radius.
A used action with positive gain there would have $d_{ia}^t$
bounded away from zero. For a used action with negative gain,
$x^{t-1}$ is in the larger ball for all late visits since the steps
vanish. A negative gain there could yield a positive score at $t$
only from a positive score at $t-1$. Hence $d_{ia}^{t-1}$ would be
bounded away from zero. Both alternatives contradict \cref{lem:step}.

\emph{An invariant projection.}
If another limit point exists, choose a closed ball about $p$
excluding it, with twice the radius still inside the neighborhood
above. Take passages starting at $x^{a_k}\to p$, $a_k\to\infty$,
and ending at the first $x^{b_k}$ outside the ball. Vanishing steps
and compactness give a subsequence of exit points tending to a
boundary point $y$. Thus $p$ and $y$ have the same $I_i,N_i$.
Write $e=y-p$ and let $B_0$ be the symmetric Hessian of the
restricted potential on the affine hull. Every $e_i$ is supported
on $I_i$ and sums to zero. By \cref{eq:localsets}, throughout each
late passage, including the last update, the actions in $I_i$ stay
positive. Hence for $a_k\le t<b_k$,
\[
 e\cdot d^t=e\cdot\nabla\Phi(x^t)
 =e\cdot\nabla\Phi(p)+(B_0e)\cdot(x^t-p)=0 .
\]
Indeed the gradients at $p$ and $y$ are each constant within each
$N_i$. The first term vanishes because each $e_i$ is supported on $I_i$ and sums to zero.
The difference of the gradients equals $B_0e$ because the potential
is quadratic. It annihilates $x^t-p$ by the second inclusion in
\cref{eq:localsets}.

Sum over the passage and pass to the limit at both ends. We obtain
\[
 0=e\cdot(Q(y)-Q(p))
 =\sum_i\rho_i(\|p_i\|+\|y_i\|)
       \bigl(1-\cos\angle(p_i,y_i)\bigr).
\]
All terms are nonnegative. Since $y\ne p$ and distinct probability
vectors cannot be proportional, at least one is strictly positive.
Thus there is only one limit point. Compactness gives convergence
and \cref{lem:step} identifies the limit as Nash.
\end{proof}

\subsection{Simultaneous Updates under Payoff Perturbations}\label{app:generic}

\begin{proof}[Proof of \cref{thm:order}(iv)]
Generic finiteness of Nash equilibria \citep{swenson20} alone does
not settle this question. At a limit point, an unused action might
still be profitable. We instead show that only finitely many points
can be stationary on their own support faces.

The perturbed game is exact with potential
$\Phi(x)+\sum_i\langle \xi_i,x_i\rangle$, since changing one action
adds the same payoff difference to the potential.
For a player who attains positive norm, the support argument in the
proof of \cref{thm:order}(ii) gives zero gain on each action used at
a limit point. It uses only \cref{lem:step} up to this conclusion.
A player whose norm stays zero uses her initial mixture throughout.
Under RM each score is nonpositive, while their average under that
mixture is zero at every time because the initial scores vanish.
Thus every score on the support stays zero, and so does every
increment there. Under RM$+$ any positive gain would activate the
player. Hence every limit point is stationary on its support face.

On a positive-dimensional face, omit one reference action per player
to give affine coordinates. The perturbation adds a constant vector
of action differences to the restricted gradient. This linear map of
$\xi$ is onto, so the added vector has a density. By Sard's theorem
its negative is almost surely a regular value of the unperturbed
polynomial gradient on the affine hull. The inverse function theorem
isolates every zero of the perturbed gradient there. Its zero set
on the closed face is compact and therefore finite. There are only
finitely many faces and vertices. This event depends only on payoffs,
so it works for every start at once.

By \cref{lem:step} the steps vanish. Two different limit points would
force infinitely many visits outside disjoint small neighborhoods of
the finite candidate set, giving another limit point by compactness.
Thus the run converges, and \cref{lem:step} identifies its limit as Nash.
\end{proof}

\subsection{Worst-Case Error at a Prescribed Round}\label{app:rates}

We derive the common-profile estimate we need from \cref{eq:step}.\footnote{%
The abstract of \href{https://arxiv.org/abs/2608.17417}{arXiv:2608.17417}
reports a related result for alternating RM$+$. The preprint was withdrawn
by arXiv because authorship and affiliation could not be verified.
Our proof is independent of this work.}

\begin{proof}[Proof of \cref{prop:rates}]
We first bound the number of rounds with a large deviation under
RM$+$. To control the last such round, we will need the restrictions
that two actions impose on the opponent's responses.

\emph{Squared gaps under RM$+$.}
For either rule, summing \cref{eq:step} from zero scores yields
$\sum_i r_i^t\le\sqrt m$ with $m=\max(m_1,m_2)$ since the potential can
increase by at most one. As in \cref{eq:syncplus}, for RM$+$
each positive gain equals its score increment. Let $a_{it}$ be the largest gain
at player $i$'s update in round $t$. Then $a_{it}^2\le\|d_i\|^2$.
At the end of the round the row player's gain equals $a_{1,t+1}$.
The column player's gain is at most $a_{2t}$ since the row mixture
has stayed fixed during her update and $J_2\ge0$. Thus \cref{eq:step} gives
\begin{equation}\label{eq:sumplus}
 \sum_{t=1}^T G_t^2
 \le \sum_{t=1}^{T+1}\sum_i a_{it}^2
 \le \sum_i (r_i^{T+1})^2 \le m .
\end{equation}

\emph{Two actions each.}
Write the rows as $(a,b)$ and $(c_0,d)$ and the columns as $C,D$.
At any Nash profile used actions have zero gain and all others have
nonpositive gain, so \cref{eq:rm} preserves the profile for either rule.

If row means differ, relabel so $a+b>c_0+d$. The first row is chosen.
A column tie leaves an equilibrium. Otherwise label the better column
$C$, so $a>b$. If $a\ge c_0$ we have equilibrium. If $a<c_0$,
then $d<a+b-c_0<b<a<c_0$, making $C$ strictly optimal against both rows.

If row means tie, the row mixture stays uniform. A column tie again
gives equilibrium. Otherwise take $a+c_0>b+d$, so the column player
selects $C$. If $a=c_0$ we are done. Otherwise relabel so $c_0>a$.
The two mean comparisons imply $c_0>d$. Starting the next round with
zero row scores, the row player selects the second row and $C$ stays
optimal.

In the only case requiring a time bound, the column stays at $C$.
The row payoff is nondecreasing by \cref{eq:step}. Thus $G_t$ decreases
weakly and equals the next increment of the best row's score $R_B$.
Clipping preserves this nonnegative increment. Since $R_B^1\ge-1/2$,
\[
 T G_T\le\sum_{t=1}^T G_t=R_B^{T+1}-R_B^1\le\sqrt2+1/2 .
\]
For the lower bound take rows $(3/4,1/2)$ and $(3/4+e,0)$ with
$e=1/(32T)$. Round one selects the first row and $C$. The first row's
score starts at $(1/2-e)/4\ge15/128$ and loses at most $e$ per round.
The positive part of the second score starts at zero and grows by at
most $e$ per round. At time $T$ the first is at least $11/128$ and
the second at most $4/128$, so $G_T\ge e/2$. Squaring the upper bound
and summing gives $S(T)=O(1)$. The example at $T=1$ supplies the
constant lower bound at every horizon.

\emph{One extra action.}
Let $N=T-1\ge96$ and $0\le\alpha\le1/32$. We use the block
\begin{equation}\label{eq:rateblock}
\begin{array}{c|cc}
   & C & D\\ \hline
 A &3/4&1/2\\
 B &3/4+\alpha&3/4+\alpha+1/32
\end{array}
\end{equation}
With two rows, fill the other $m_2-2$ columns by $(1/2,0)^\top$.
With at least three rows, fill the other columns by copies of $C$ and
add zero rows. We count all copies as $C$.
For \cref{fig:late} we use $m_1=2$, $m_2=3$ and $\alpha=1/4096$.
We iterate \cref{eq:rm} for 3,000 rounds with the row player first
and record the gap after both updates. Write $p_j,y_j$ for the
probabilities of $B,D$ after round $1+j$.

For two rows the means $a=1/2+1/(4m_2)$ and
$b=(3/2+2\alpha+1/32)/m_2$ satisfy $a>b$, so $p_0=0$.
For at least three rows they are $a=3/4-1/(4m_2)$ and
$b=3/4+\alpha+1/(32m_2)$. Since $40/64\le a<b\le51/64$ and $m_1\ge3$,
both scores are positive and
\[
 p_0=\frac12+\frac{m_1(b-a)}{2(m_1-2)(a+b)}
 \ \in\ (1/2,62/91]\subset(1/2,7/10).
\]
On the block the payoff differences of $D$ over $C$ and $B$ over $A$
are respectively
\begin{equation}\label{eq:ratefield}
 w(p)=(9p-8)/32,\qquad \lambda(y)=\alpha+9y/32 .
\end{equation}
Since $w(p_0)<0$ and the added columns tie $D$ in the two-row case,
only $C$ and its copies have positive column scores after round one.
The added zero rows and the columns $(1/2,0)^\top$ cannot enter.
Within the block each player earns at least $1/2$, and those deviations
pay at most $1/2$.

\emph{Choosing the parameter.}
For RM$+$ let both players update. For RM hold the column at $C$ after
round one until we justify this choice. Along either path $p_N$ is
continuous in $\alpha$ since both positive score norms stay nonzero by
\cref{lem:step}. The mass $p_j$ never decreases by \cref{eq:ratefield}.
At $\alpha=0$ it stays at $p_0$ and $C$ stays optimal.
At $\alpha=1/32$, until $p_j=1$ the score of $A$ stays positive,
so the score of $B$ minus that of $A$ increases by at least $1/32$
per step, including under clipping. The initial difference is at least
$-1$, giving $p_{32}\ge1/2$. Thereafter $A$ loses at least $1/64$
per step before clipping and its first score is at most one.
Hence $p_{96}=1$.

The intermediate value theorem gives a parameter on each path
with $p_N=17/18$. At this mixture $w(p_N)=1/64$. By
\cref{eq:ratefield} the row player can gain at least $y_N/64$ and
the column player can gain $(1-y_N)/64$. Thus $G_T\ge1/128$
regardless of the final column response.

\emph{Why the column stays at $C$ under RM.}
We show that every prefix average of $p_1,\ldots,p_N$ is below $8/9$.
Monotonicity reduces this to the full average. Write $u_j,v_j$ for
the signed row scores on the path with the column held fixed. Since
$p_j\le p_N<1$, $u_j>0$. The row update gives
\begin{equation}\label{eq:ratescores}
 u_j=u_{j-1}-\alpha p_{j-1},\qquad
 v_j=v_{j-1}+\alpha(1-p_{j-1}),\qquad
 v_j-u_j=v_0-u_0+j\alpha .
\end{equation}
With two rows $u_0=-v_0=k=(a-b)/2>0$. Since $v_N>u_N$, we have
$N\alpha>2k$. Summing the first identity gives
\[
 \frac1N\sum_{j=1}^Np_j
 =\frac{k-u_N}{N\alpha}+\frac{p_N-p_0}{N}<\frac12+\frac1N<\frac89 .
\]
With at least three rows both scores stay positive. Since $p_j\ge1/2$,
$s_j=u_j+v_j$ is nonincreasing. By \cref{eq:ratescores},
$p_j-p_{j-1}=\alpha(p_{j-1}^2+(1-p_{j-1})^2)/s_j$ is nondecreasing
because its numerator is nondecreasing.
The sequence lies below its endpoint chord, giving
\[
 \frac1N\sum_{j=1}^N p_j\le
 \frac{p_0+p_N}{2}+\frac{p_N-p_0}{2N}
 \le\frac{7/10+17/18}{2}+\frac1{2N}<\frac89 .
\]
Thus every prefix sum of $w(p_j)$ is negative. The initial score of
$D$ is strictly negative, and each copy of $C$ keeps its positive
score. Induction shows that the fixed-column path is the actual RM
trajectory through round $T$.

\emph{Duration.}
At time $N$ let $s_N=u_N+v_N$. With two rows $s_N\ge k$ by
\cref{lem:step}. With at least three rows $v_0>u_0$.
In both cases \cref{eq:ratescores} gives
$N\alpha=(8/9)s_N-(v_0-u_0)\le3s_N$.
For $N-j\le N/108$ put $z=(N-j)\alpha\le s_N/36$.
Then $u_j\le u_N+z$ and $v_j\ge v_N-z>0$, so
\[
 p_j\ge (v_N-z)/s_N\ge11/12,\qquad
 G_{1+j}\ge w(p_j)\ge1/128 .
\]
These are the last $\lceil T/108\rceil$ rounds. Together with
$G_t\le1$ this gives the linear order for RM. The RM$+$ example at $T=97$ contributes to every longer sum.
This matches \cref{eq:sumplus}.
\end{proof}

\subsection{Generating Initial Scores from Uniform Play}\label{app:start}

\begin{proof}[Proof of \cref{lem:start}]
We first arrange that every player has a positive score. Two extra
players can then select the required payoffs in the first two rounds.

\emph{Zero norms.}
By \cref{lem:step} each norm stays positive once positive.
After a finite prefix we can therefore fix all players whose
norms stay zero and substitute their strategies into the potential.
If there are any such players, replace them by one player with a
baseline action of score one. For each fixed player $i$ and action
$a$, give her another action with the current score $R_{ia}$. When she
chooses it, add $g_{ia}$ evaluated at the substituted profile to the
restricted potential. This is affine in each remaining strategy.
As long as she plays the baseline, each other score evolves exactly
as its original counterpart and stays nonpositive. Induction therefore
preserves both the path of the remaining players and all gains.

\emph{Two preliminary payoffs.}
For each player of the target game $M$ we choose $a_i$ with score
$b_i>0$. Add a copy $\bar a_i$ penalized by more than the range
of $M$ in the common payoff $M_2$. Use
\[
 M_0=\sum_i b_i(x_{ia_i}-x_{i\bar a_i}),\quad
 M_1=\sum_i\sum_{a\in A_i\setminus\{a_i\}}R_{ia}x_{ia}.
\]
From uniform play $M_0$ selects $a_i$ with scores $b_i,-b_i$
on the pair and zero elsewhere. Then $M_1$ fills the other scores.
Each copy still has a negative score. Its penalty makes its payoff
lower than the payoff at any profile of original actions. Thus the copies
stay unused and leave the gap unchanged.

For binary players label $a_i$ by $0$, omit copies and set $M_2=M$.
Use linear $M_0,M_1$ with coefficients $-2b_i,b_i+R_{i1}$
on the probability of $1$. This yields $(b_i,-b_i)$ then
$(b_i,R_{i1})$.

\emph{One fixed game.}
Subtract each $M_j$'s value at uniform play. With two additional
players choosing action $1$ with probabilities $b,c$, use
\begin{equation}\label{eq:controller}
 M_2+2(1-b)(M_0-M_1)+2(1-c)(M_1-M_2)+K_b b+K_c c(2b-1).
\end{equation}
Take $K_b,K_c$ above twice the respective sup norms of the
differences. The first player strictly prefers $1$. The second
initially ties and strictly prefers $1$ once $b=1$. Thus
$(b,c)$ goes from $(1/2,1/2)$ to $(1,1/2)$ to $(1,1)$ and
stays there. In particular the first two profiles each admit a strict
improvement. Thereafter neither extra player has a profitable deviation.
Substitution gives $M_0,M_1,M_2$ up to constants.
\end{proof}

Algorithm~\ref{alg:game} combines the binary case with \cref{lem:copies}.
It constructs the payoff table once. Starting with zero scores and
uniform strategies, two rounds of simultaneous RM reproduce the input
scores in each group. For our counterexample the nested intervals in
\cref{lem:travel} establish the existence of the required initial score.

\begin{algorithm}[H]
\caption{From a polynomial and prescribed scores to a binary game with a uniform start}
\label{alg:game}
\begin{algorithmic}[1]
\REQUIRE Polynomial $F(y_1,\ldots,y_k)$ and score pairs $(b_j,s_j)$ with $b_j>0$ for action $0$.
\STATE Set $d\gets\max\{1,\max_j\deg_{y_j} F\}$. Create $d$ binary players for each $j$.
\STATE For every $j$, replace each power $y_j^a$ by the mean of $\prod_{\ell\in D}y_{j\ell}$ over the $a$-subsets $D$ of group $j$.
\STATE Let $M_2$ be $d$ times the resulting polynomial.
\STATE Set $M_0\gets-2\sum_{j,\ell}b_jy_{j\ell}$ and $M_1\gets\sum_{j,\ell}(b_j+s_j)y_{j\ell}$.
\FOR{$i=0,1,2$}
  \STATE Subtract $M_i(\tfrac12,\ldots,\tfrac12)$ from $M_i$.
\ENDFOR
\STATE Set $K_b\gets1+2\|M_0-M_1\|_\infty$ and $K_c\gets1+2\|M_1-M_2\|_\infty$ using the binary vertices.
\STATE Add two binary players and return \cref{eq:controller} evaluated at every pure profile as the common payoff.
\end{algorithmic}
\end{algorithm}

\subsection{Constructing the Four Regions}\label{app:regions}

We give the interpolation argument for \cref{eq:basins}. We use a smooth plane diffeomorphism $\psi$
sending the centers to centers $a_i$ of disjoint unit disks and
the labeled points within $1/4$ of their assigned centers.
The targets can be chosen distinct from all source points.
For each pair choose a smooth path avoiding the remaining finite set of
sources and targets. A smooth time-dependent vector field supported in
a narrow tube about the path and equal to its velocity on the path
moves the point to its target and fixes all other points. Compose these
flows, moving the points one at a time.
On the inverse disks start with
$A_0=\sigma_i-|\psi-a_i|^2$, $A_1=\tau_i$. Extend smoothly
with cutoffs and approximate in $C^2$ on a box by polynomials
by Gaussian smoothing and Taylor truncation. Restore the values
and first derivatives at $C_i$ by adding affine functions times
$\prod_{l\ne i}\bigl(|X-C_l|^2/|C_i-C_l|^2\bigr)$. Each product multiplier has value one at its own
center and vanishes to second order at the others. Match the value
error there first, then choose the linear coefficients to match the
remaining gradient error. These corrections are
arbitrarily small in $C^2$. Negative definiteness near the centers
and compactness away from them preserve \cref{eq:basins} and all
strict margins.

\subsection{The Common Return Time}\label{app:return}

Fix an incoming curve and a desired label $i$ in \cref{lem:return}.
We will choose an integer $J$, let the pulse run for $2J+2$ steps,
and wait another $t$ steps. Two outputs of the pulse matter. Its
displacement is quadratic in the last amplitude, whereas the deficit
to be repaid during the wait is linear in that amplitude. We use the
first output to select a region and the second to recover the interval
$I$ at one integer time.

We differentiate only at fixed times. In particular $s$, the
coefficients evaluated at the initial midpoint, and the integers
$J,t$ are constant across the interval being differentiated.
We first extend each chosen branch smoothly to the whole interval.
We then check the signs that make this the actual RM trajectory.
All estimates use \cref{eq:incoming} and hold up to the stopping
conditions of \cref{lem:return}. The order of the choices and the
numerical margins are detailed in Appendix~\ref{app:parameters}.

\paragraph{Selecting a range of amplitudes.}
Write $R=(r_v,r_u,r_{x_1},r_{x_2},b_q,b_z)$, $S=(V,u,R)$ and
$Y=(V,u,X)$. Let $a,b$ be the reciprocals of $b_q,b_z$ at the
initial midpoint. During amplification the intended signs are
$Z>0$ and $U>0$ at even times, $U<0$ at odd times.
With $\chi=1$ on even updates and $\chi=0$ on odd updates, the
linear part in $(U,W)$ at the limiting scale is
\[
 \mathcal L_\chi=\begin{pmatrix}
 1-9a\chi&b\\ B^2a\chi&1-\gamma b
 \end{pmatrix},\qquad M=\mathcal L_0\mathcal L_1 .
\]
For $a=b=1$, the eigenvalues of $M$ are $2$ and $1791/1100$.
The leading right and left eigenvectors are $(1,-r_f)$ and
$(1,10/119)$, with $r_f=90/11$. Put $c=200/11$, $d_0=691/209$
and $C_f=(1-900/1309)^{-1}$. We use the actual larger eigenvalue
$\lambda_f$ of $M$ in the scaling, since the number of pairs
diverges. For $j\ge0$ define
\[
 t_j=h_0\lambda_f^j,\qquad l_j=t_j/p_0,\qquad
 \rho_j=\lambda_f^{-j},\qquad a_j=C_f(\beta+2)l_j .
\]
Here $t_j$ is a score scale used in normalizing pair $j$. Choose $J$ so that on a
subinterval of $I$ of length $.02$ in $\log a_J$ we have
\begin{equation}\label{eq:window}
 a_*=a_J,\qquad .54\le\zeta_*:=B/(ca_*)\le .87 .
\end{equation}
Indeed the admissible windows in $\log(\beta+2)$ have width
$\log(.87/.54)$ and spacing $\log\lambda_f$. The input interval
has length $\log(2.95/2.25)$, less than this width but more than
the gap between windows by at least $.04$ for $\lambda_f$ close
to two. At most one gap splits the input, leaving the required
interval on at least one side. Since $l_0=H\nu$ and $l_J\asymp1$,
$J\to\infty$, $J=O(|\log s|)$ and $\sum_{j\le J}l_j^2=O(1)$.

On this interval $4a_*^2/3$ lies strictly inside $(.015,.5)$
and spans at least $.04$ in log scale. Every label occurs on
the grid of \cref{sec:field} every $.004$ in log scale. Choose a
point with label $i$ away from both endpoints. Restrict to a
closed interval $D\subset I$ on which $C_l+(4a_*^2/3)e_1$ lies
in the inner half of its prescribed neighborhood, where $C_l$
is the incoming center. The grid is finite and
$\partial_\beta a_*=C_f l_J\asymp1$, so both $|D|$ and the
spatial margin have uniform positive lower bounds.

\paragraph{Amplification for a prescribed number of steps.}
As the reference system use
\[
 A^{\rm lin}_0=(\beta h_0,0),\qquad
 A^{\rm lin}_{j+1}=M A^{\rm lin}_j+2h_0e_1 .
\]
The forcing acts twice because $\mathcal L_0e_1=e_1$.
Spectral decomposition gives
\begin{equation}\label{eq:affine}
 \frac{A^{\rm lin}_j}{t_j}=
 C_f(\beta+2)(1,-r_f)+O_{C^1}(\epsilon_0+\theta^j).
\end{equation}
The leading projection of $e_1$ at unit reciprocals is
$C_f(1,-r_f)$. It varies smoothly with $a,b$. The forcing adds
$2(1-\lambda_f^{-j})/(\lambda_f-1)$ to $\beta$ in that projection.
Choose $\theta<1$ with $\theta\lambda_f$ larger than both one
and the smaller eigenvalue, uniformly for small $\epsilon_0$.
Here and below $C^1$ on $D$ includes the derivative in $\beta$.

\begin{claim}[Uniform approximation of the pulse]\label{cl:fast}
Extend the indicated branches through the update from time $2J$
to $2J+1$. Uniformly for $0\le j\le J$,
\begin{equation}\label{eq:fastapprox}
 \left\|\frac{(U,W)_{2j}-A^{\rm lin}_j}{t_j}\right\|_{C^1(D)}
 \le C(1+C_*)/H+o(1).
\end{equation}
The same bound holds at $2j+1$ with reference
$\mathcal L_1 A^{\rm lin}_j+h_0e_1$ in the same units.
Throughout the pulse $S_\beta=o(1)$ and $X_\beta=O(1)$.
\end{claim}

\begin{proof}
For both steps of pair $j$ use $\xi=(U,W)/t_j$. We first work
on bounded sets of $\xi,X$ and in a fixed neighborhood of $V=1$.
We justify these bounds by a first-exit argument below.
All coefficient bounds in the next two steps include first partial
derivatives in $(\xi,Y,R)$.

\emph{Scaling a single update.}
Solving for $q,z$ on the chosen branches gives
\[
 \widehat q:=\frac q{t_j}=\frac{\chi\xi_U}{b_q+\chi t_j\xi_U},
 \qquad
 \widehat z:=\frac{z-P}{t_j}=
 -\frac{(1-P)\xi_W}{B(b_z/(1-P)-t_j\xi_W/B)} .
\]
These denominators stay bounded away from zero even for the
extended formulas. Substitution in \cref{eq:field} gives
\[
 \frac{D_v}{s}=\nu V^{m-1}K+
 s^6l_j\left[(m+2)H\nu V^{m+1}\widehat q+
 4V^3(\gamma\widehat z+B\widehat q)\right].
\]
In particular the term from $q\partial_v h/s$ retains the factor
$H\nu s^6l_j$ under differentiation of its coefficient.
We take $s$ small enough that $H\nu\le s^6$. In \cref{eq:interior}
subtract the value of $\Delta V$ at $\xi=0$ and use the smooth
divided difference of $\lambda D_v$ in $D_v$. This yields
\begin{equation}\label{eq:fast}
\begin{aligned}
 \Delta V&=\nu F_0(Y,R)+s^6l_j F_1(\xi,Y,R),&
 \Delta u&=O(s^m),\qquad \Delta R=O(p_0^2),\\
 \Delta X&=O(\omega_j),&
 \omega_j&=\delta+\nu+s^6+l_j^2 .
\end{aligned}
\end{equation}
To see the other scales, $D_q,D_z=O(t_j)$ because
$h/t_j=\rho_j V^{m+2}$. Hence $\Delta b_q=O(t_j^2)$ and
$\Delta b_z=p_0t_j K_z$ with bounded $K_z$. The four norm
increments are quadratic in their differences, with
$D_v=O(s\nu+s^7l_j)$ and $D_x=O(s^{m-8}+t_j^2)$.
Here $X'=(x'/s^8)/(V')^8$ and $q^2/s^8=l_j^2\widehat q^2$.
Only this last term can move $X$ by order one in a single update.

\emph{The moving origin of $W$.}
On every prefix under consideration, \cref{eq:incoming,eq:fast}
give $V=1+O(s)$ and $b_q,b_z$ within $O(s+(J+1)p_0^2)=O(s)$
of their initial midpoint values. This comparison to the midpoint
is essential, since an error of order $\epsilon_0$ per pair could
accumulate over $J$ pairs. In the same units write
$\xi^+=\mathcal L_\chi\xi+\rho_j e_1+\mathcal R_\chi$.
The remainder satisfies
\begin{equation}\label{eq:forcing}
 |\mathcal R_\chi|=O(s+\rho_j/H),\qquad
 |\partial_\xi\mathcal R_\chi|=O(s),\qquad
 |\partial_Y\mathcal R_\chi|=O(s+\rho_j),\qquad
 |\partial_R\mathcal R_\chi|=O(1).
\end{equation}
Indeed, replacing $\widehat q,\widehat z$ by $a\chi\xi_U,-b\xi_W/B$
costs $O(s)$ in value and in the $\xi,Y$ partials, and $O(1)$
in the $R$ partials. The factors $1-q,1-z$ differ from one
by $O(p_0)$ and $x_1=O(s^8)$. The forcing error
$\rho_j(V^{m+2}-1)$ has $Y$ derivative $O(\rho_j)$ and no
$\xi$ derivative.

We must also track the change in the reference score
$b_zP/(1-P)$. Set $f(V)=V^4/(1-p_0 V^4)$ and
$V_0=V+\nu F_0$. With $f[x,y]$ the divided difference extended
by $f'(x)$ on the diagonal, the exact decomposition is
\begin{equation}\label{eq:origin}
 \frac B{t_j}\Delta\!\left(\frac{b_zP}{1-P}\right)
 =B b_z\frac{\nu}{l_j}F_0 f[V,V_0]
  +B b_z s^6 F_1 f[V_0,V']+Bp_0^2 K_z f(V').
\end{equation}
Only the first term has a factor $\nu/l_j=\rho_j/H$, and it
is independent of $\xi$. This gives the distinct derivative bounds
in \cref{eq:forcing}.

\emph{Two successive updates.}
Use the maximum norm in the eigenbasis of $M$, uniformly equivalent
to the Euclidean norm. At time $2j$ put
$E_j=|\xi_\beta|$, $D_j=|Y_\beta|$, $P_j=|R_\beta|$ and
$B_j=E_j+D_j+P_j$. Write $\mathcal E_j$ for the error of one
pair relative to $M(U,W)_{2j}+2h_0e_1$. For $j<J$,
\[
 \frac{\mathcal E_j}{t_j}=
 \mathcal L_0\mathcal R_1(\xi,Y,R)
 +\mathcal R_0(\xi^+,Y^+,R^+).
\]
The three derivative norms at the intermediate step are at most
$CB_j$, $D_j+C\omega_j B_j$ and $P_j+Cp_0^2 B_j$, respectively.
In particular the change in $Y$ contributes a term
$C\rho_j\omega_j B_j$. Since $\rho_j l_j^2=H\nu l_j=O(s^6)$,
this is $O(sB_j)$. Thus
\begin{equation}\label{eq:pairerr}
 \frac{|\mathcal E_j|}{t_j}\le C(s+\rho_j/H),\qquad
 \frac{|\partial_\beta\mathcal E_j|}{t_j}
 \le C(sB_j+P_j+\rho_jD_j).
\end{equation}

\emph{Closing the bounds on the state.}
Choose a uniform upper bound for $|A^{\rm lin}_j|/t_j$ from
\cref{eq:affine}. Allow one extra unit at even times, and at
odd times allow two units above the supremum of the one-step
affine images of that larger box. Next choose a box for $X$.
Summing the $q^2$ contributions to $x/s^8$ costs at most
$C\sum_j l_j^2$, where $C$ depends only on the preceding boxes
and the interior coefficients. With room for this displacement
and the factor $V^{-8}$, fix the box before taking $s$ small
enough that $(J+1)\delta\sup_{\rm box}|A_X|=o(1)$.
By \cref{eq:fast}, $V,u,R$ change by $o(1)$ on any prefix.
All four interior probabilities and their two scores stay away
from zero, and their payoff differences vanish uniformly.

An odd first exit of $\xi$ is excluded by \cref{eq:forcing}.
For an even first exit, iterate \cref{eq:pairerr} through the
update causing that exit. Since $\|M\|=\lambda_f$, division by
$t_j$ bounds the discrepancy from the reference by
\[
 \left|(\beta V^{m+2},W/h_0)_{0}-(\beta,0)\right|
 +\lambda_f^{-1}\sum_{k<j}|\mathcal E_k|/t_k
 \le C\bigl((J+1)s+(1+C_*)/H\bigr).
\]
This is below the unit allowance for large $H$ and small $s$.
The bounds therefore hold through $2J+1$.

\emph{Closing the derivative bounds.}
Changing units by $\lambda_f$ between pairs gives
\begin{equation}\label{eq:partials}
 E_{j+1}\le E_j+C(sB_j+P_j+\rho_jD_j),\quad
 D_{j+1}\le D_j+C\omega_jB_j,\quad
 P_{j+1}\le P_j+Cp_0^2B_j .
\end{equation}
Weighting $P_j$ by $J+1$ controls its repeated contribution
to the first inequality. The one-step growth factor of
$E_j+D_j+(J+1)P_j$ is at most
\[
 1+C\bigl(s+(J+1)^{-1}+\rho_j+\omega_j+(J+1)p_0^2\bigr).
\]
The sum of the terms in parentheses is bounded. The initial
weighted quantity is bounded by \cref{eq:incoming}, since
$P_0=O(s)$. Thus $B_j=O(1)$, $P_j=O(s+Jp_0^2)$ and
$|\partial_\beta(V,u)|=O(s+(J+1)(\nu+s^6))$ by \cref{eq:fast}.
Also $\sum_{j<J}\rho_jD_j=o(1)$ because $D_j\to0$ for fixed $j$
by \cref{eq:partials} and the tail is uniformly geometric.
The sum of the derivative errors in \cref{eq:pairerr} is therefore
$o(1)$. The initial normalized error is $O(s+C_*/H)$ in $C^1$
by \cref{eq:incoming}. The same matrix summation gives
\cref{eq:fastapprox}, and one use of \cref{eq:forcing} gives
the odd-time estimate.
\end{proof}

\paragraph{The change of branch.}
Write $F\simeq G$ when
$\|F-G\|_{C^1(D)}\le C(\epsilon_0+(1+C_*)/H)+o(1)$.
We use this notation only for quantities in fixed units. All
strict inequalities below have margins independent of the
incoming curve after the choices of Appendix~\ref{app:parameters}.

\begin{claim}[Landing and deficit]\label{cl:landing}
On $D$ the actual trajectory has alternating signs of $U$ up
to time $2J+1$. The first negative $Z$ occurs at $2J+1$.
At $2J+2$ we have $U<0$, $Z>0$ and
\begin{equation}\label{eq:landing}
 X\simeq C_l+(4a_*^2/3)e_1,\qquad
 J_{\rm eff}:=(U+W/\gamma)/p_0\simeq-2d_0 a_* .
\end{equation}
At this time $\Psi_i<1/8$, $S_\beta=o(1)$,
$X_\beta=O(1)$ and $0<(z-P)/p_0<.8$.
\end{claim}

\begin{proof}
\emph{Signs up to the last pair.}
We first take $a=b=1$. The affine pair preserves the cone
$U\ge h_0/4$, $-r_fU\le W\le0$. Indeed the even update gives
$U'=-8U+W+h_0\le-4U$ and $0<W'\le cU$.
On the next update $U''\ge2U+2h_0$ and
$W''=-\kappa W'\ge-2r_f U$. These bounds give strict signs of
$U$ for every fixed initial segment of the reference system.
For later pairs the leading vector in \cref{eq:affine} has first
coordinate positive and its one-step image has first coordinate
negative, uniformly away from zero in the units $t_j$.
Choose a fixed cutoff so that the geometric tail and $\rho_j$
are smaller than these sign margins and the threshold margins below.
Continuity on the finite initial segment and \cref{cl:fast}
then give the signs of $U$ throughout.

The remaining test is $Z>0$, equivalently
$W<Bb_zP/(1-P)$. Dividing by $p_0$, the threshold is
$B+O(\epsilon_0)+o(1)$. For any fixed early pair $W/p_0=o(1)$.
On later even steps $W<0$. On the later odd steps the leading
value of $W/p_0$ is $c a_*\lambda_f^{j-J}$, since at unit
reciprocals $\mathcal L_1(1,-r_f)=(-8-r_f,c)$.
By \cref{eq:window} it is at most $B/(.54\lambda_f)<B$ for
$j<J$, and at least $B/.87>B$ for $j=J$. Thus all preceding
updates use the proposed branch, and
\[
 (U,W)_{2J+1}/p_0\simeq a_*(-8-r_f,c).
\]

\emph{The truncated update.}
At time $2J+1$ both $q$ and $z$ vanish. The actual differences
are $D_q=h+BP$ and $D_z=\gamma P$.
Here $h/p_0=o(1)$, $P/p_0=1+o(1)$ and the change of the origin
in $W$ is $o(p_0)$, including derivatives, by \cref{eq:fast}
with $q=z=0$ and $z-P=-P$. Using $B=c a_*\zeta_*$ gives
\begin{equation}\label{eq:afterclip}
 (U,W)_{2J+2}/p_0\simeq
 a_*\bigl(2-c+c\zeta_*,c(1-\gamma\zeta_*)\bigr).
\end{equation}
The first coefficient is at most $-4/11$ and the second
is strictly negative. Thus $U<0$ and $Z>0$. Inverting the
positive-score formula gives
$(z-P)/p_0\simeq\gamma-1/\zeta_*$, strictly between zero
and $.8$. In $J_{\rm eff}$ the two terms involving $\zeta_*$
cancel because $2-c+c/\gamma=-2d_0$. Every derivative used here
is taken on one fixed branch with a strict sign at both ends.

\emph{Displacement.}
For $0\le j\le J$, \cref{eq:affine,cl:fast} give
\[
 \frac{q_{2j}}{p_0}=l_j
 \bigl[C_f(\beta+2)+O_{C^1}(\epsilon_0+(1+C_*)/H+\theta^j)
                  +o_{C^1}(1)\bigr].
\]
Odd terms vanish. In summing squares, the weights $l_j^2$
have bounded sum and $\sum_{j\le J}l_j^2\theta^j=o(1)$
by splitting at any fixed cutoff and then increasing it.
The geometric sum therefore gives
$\sum_{n=0}^{2J+1} q_n^2/p_0^2\simeq a_*^2/(1-2^{-2})$,
including the derivative, since $\lambda_f=2+O(\epsilon_0)$.
In the increments of $x/s^8$ the $A_X$ terms cost
$O_{C^1}((J+1)\delta)$ by \cref{cl:fast}.
The coefficients $\lambda$ for $x_1,x_2$ differ from one by
$O_{C^1}(\epsilon_0)+o_{C^1}(1)$, and $V=1+o_{C^1}(1)$.
Since $p_0^2=s^8$, we obtain the displacement in \cref{eq:landing}.
The reserved spatial margin gives $\Psi_i<1/8$.
On the last update \cref{eq:fast} gives
$\Delta S_\beta=o(1)$ and $X_\beta=O(1)$.
\end{proof}

\paragraph{The long wait.}
Restart the clock at $2J+2$. Force $q=0$ for
$0\le n\le N_w:=\lfloor10/(H\nu)\rfloor$, still updating $U$.
This auxiliary trajectory agrees with RM up to and including
the next state with $U>0$. Write $E=(z-P)/p_0$.
We work in the chosen region and in a fixed neighborhood of
$V=1$ with $V^4\ge.9$ and $1/2\le V^{m+2}\le2$.

\begin{claim}[Tracking and attraction]\label{cl:track}
Throughout the auxiliary wait $Z>0$, $\Psi_i\le1/4$ and
$|E_n|\le .8(.95)^n+20C_P\nu$ with $C_P$ independent of $H$.
The total variations of $V,u,R$ are respectively
$O(1/H+s^6)$, $O(s^2/H)$ and $O(p_0^2)$.
After $O(\delta^{-1}|\log s|)$ steps we have
$|X-C_i|=O(\nu/\delta)$ for the rest of the wait.
\end{claim}

\begin{proof}
\emph{Tracking the moving target.}
First extend the positive formula for $z$. By
\cref{eq:field,eq:interior}, with $\lambda_z$ the coefficient
for $z$,
\begin{equation}\label{eq:tracking}
 E'=(1-\gamma\lambda_z)E-\Delta P/p_0,\qquad
 |\Delta P|/p_0\le C_P(\nu+s^6|E|).
\end{equation}
Indeed $D_v/s=\nu V^{m-1}K+4\gamma s^6 V^3 E$ and
$P/p_0=V^4$. This gives $C_P$ independently of $H$.
On $|E|\le.81$ the coefficient $\lambda_z$ tends uniformly
to $1/b_z$ as $s\to0$. Take $|1-\gamma\lambda_z|<.94$ and
$C_Ps^6\le.01$. Then
$|E'|\le.95|E|+C_P\nu$. Iterating from $E_0<.8$ in
\cref{cl:landing} keeps $|E|$ below $.81$.
Consequently $0<z=p_0(V^4+E)<1$ also at the next step.
The sum of the two updated scores remains positive, since
$b_z$ is near one and $D_z=O(p_0)$. Both scores therefore
remain positive, justifying the extension.

\emph{Total variation.}
On every prefix, $\sum |E_n|=O(1+\nu N_w)=O(1)$.
Sum $|\Delta V|\le C(\nu+s^6|E|)$ and
$|\Delta u|\le Cs^m$ to obtain the two position bounds.
Also $b_q$ stays fixed,
$\Delta b_z=\gamma p_0^2(V^4+E)E$ and the four norm changes
are bounded by a constant times the squared payoff differences.
Using $D_x=O(s^{m-8})$ and $D_v=O(s\nu+s^7|E|)$ gives
\[
 \sum_{n<N_w}|\Delta R_n|
 \le C\bigl(p_0^2+s^{14}+s^{m-14}\bigr)=O(p_0^2).
\]
The same bound applies to shorter prefixes. Together with the
incoming bounds these estimates exclude an exit through $V,u$
or the doubled tolerances for $R$ for large $H$ and small $s$.

\emph{Attraction.}
Choose $T_0=O(|\log s|)$ large enough that $.95^{T_0}\le\nu$.
We will enlarge it by a fixed factor for derivatives below.
Up to $T_0$, $\Delta X=O(\delta+\nu+s^6|E|)$ gives total motion
$O(T_0(\delta+\nu)+s^6)=o(1)$. Thus the initial strict margin
in \cref{cl:landing} keeps $\Psi_i<1/4$.
After $T_0$, $E=O(\nu)$, hence $\Delta V=O(\nu)$.
Let $\Lambda_x$ be the diagonal matrix of coefficients
\eqref{eq:interior} for $x_1,x_2$ at zero payoff difference.
Rescaling by $(V/V')^8$ costs $O(\nu)$, and evaluating these
coefficients at zero costs $O(\delta s^{m-8})=o(\nu)$ since
$m>32$. We obtain, for $c_7>0$,
\begin{equation}\label{eq:attract}
 \Delta X=\delta V^{m-16}\Lambda_x A_X+O(\nu),\qquad
 \Psi_i'\le(1-c_7\delta)\Psi_i+C\nu^2/\delta .
\end{equation}
For the inequality, the $X$ gradient of $\Psi_i$ is $-A_X$
and $\Lambda_x$ is uniformly positive definite. The first-order
change in $u$ costs at most $Cs^m\Psi_i$ by \cref{eq:basins}.
The remaining Taylor terms are bounded by
$C(\delta^2|A_X|^2+\nu^2)$, using $s^m\le\nu$.
Absorb $C\nu|A_X|$ into half of the leading decrease at a
cost of $C\nu^2/\delta$, and use $|A_X|^2\asymp\Psi_i$.

Thus $\Psi_i\le1/4$ persists since $\nu/\delta=s^{14}\to0$.
This sublevel stays uniformly away from the boundary where
$\Psi_i>3/4$, and $\Delta X=o(1)$, excluding an exit in one step.
Iteration gives
$\Psi_i(T_0+k)\le e^{-c_7\delta k}/4+C(\nu/\delta)^2$.
Use \cref{eq:basins} and take $k$ of order $\delta^{-1}|\log s|$.
\end{proof}

\paragraph{Derivatives during the wait.}
A value estimate locates a crossing separately for each input.
To choose one return time and recover the entire parameter
interval, we need to control how the state varies across inputs
at that time.

\begin{claim}[Dependence on the input]\label{cl:waitder}
Throughout the auxiliary wait, uniformly in $D$,
\[
 |S_\beta|=o(1),\qquad |X_\beta|=O(1),\qquad
 \sum_{n=0}^{N_w}\|E_n\|_{C^1(D)}=O(1).
\]
After $T_0=O(|\log s|)$ steps we also have $|E_\beta|=O(\nu)$.
\end{claim}

\begin{proof}
Separate the slow change of $S$ from the faster attraction of $X$.
On the domain of \cref{cl:track}, the updates have the form
\begin{equation}\label{eq:waitform}
\begin{aligned}
 S'&=S+\nu F_1+s^6 E F_2,\\
 X'&=X+\delta f(X,S)+\nu F_3+s^6 E F_4,
 & f(X,S)&=V^{m-16}\Lambda_x A_X,\\
 E'&=a_E E+\nu F_5 .
\end{aligned}
\end{equation}
Here the coefficients $F_j,a_E$ are local to the wait and are
bounded with their first partials in $S,X,E$. For $S$, use
$D_v/s$ from \cref{eq:tracking}, the formula for $\Delta b_z$
and the quadratic norm increments. In particular
$s^{2m-16}=o(\nu)$. For $X$, factor out $(V/V')^8$ as in
\cref{eq:attract}, now retaining the $s^6 E$ part of $\Delta V$.
For $E$, the term $\Delta P/p_0$ has the same two factors as
$\Delta V$. Since $\partial_E\lambda_z=O(p_0)$, we have
$|\partial_E E'|\le\theta_1$ for some $.95<\theta_1<1$.

\emph{Before the tracking error is small.}
Write $d=|S_\beta|$, $y=|X_\beta|$ and $e=|E_\beta|$.
Initially $d=o(1)$ and $y+e=O(1)$ by \cref{cl:landing,eq:afterclip}.
Put $b_n=\theta_1^n+\nu$. Differentiating \cref{eq:waitform} gives
\[
 e'\le\theta_1 e+C b_n(d+y),\qquad
 d'\le d+C(\nu+s^6 b_n)(d+y)+Cs^6e,\qquad
 y'\le y+C(\delta+s^6 b_n)(d+y)+Cs^6 e .
\]
Take $T_0$ large enough that $T_0\theta_1^{T_0-1}\le\nu$.
For $M_0=\sup_{n\le T_0}(d_n+y_n)$, the first inequality gives
$\sum_{n\le T_0}e_n\le C(1+M_0)$ by geometric summation.
The other two give $M_0\le C+C(T_0\delta+s^6)M_0$, so $M_0=O(1)$.
The bound on $d'$ alone now gives $d=o(1)$ on this prefix.
Convolving the first inequality with the geometric kernel gives
$e_{T_0}\le C(\theta_1^{T_0}+T_0\theta_1^{T_0-1}+\nu)=O(\nu)$.

\emph{Entering a neighborhood of the center.}
After $T_0$ put $z_*=e/\nu$. Since $|E|=O(\nu)$,
\cref{eq:waitform} yields
\begin{equation}\label{eq:slowder}
 z_*'\le\theta_1z_*+C(d+y),\qquad
 d'\le d+C\nu(d+y+z_*),\qquad
 y'\le(1+C\delta)y+C\delta d+C\nu z_* .
\end{equation}
For a fixed $C'$, consider the next $\lceil C'/\delta\rceil$
steps. Geometric summation bounds $z_*$ by $C(1+\sup(d+y))$
on each prefix. Hence $1+\sup(d+y)$ grows by a factor at most
$1+C\delta$ per step and stays bounded. The total increase in $d$
is $O(\nu/\delta)=o(1)$. By \cref{eq:attract}, a sufficiently
large fixed $C'$ puts $X$ in a sublevel set where the $X$-Hessian
of $A$ is uniformly negative definite and keeps it there.

\emph{The remaining $O(1/(H\nu))$ steps.}
Here $\Lambda_x$ is close to the identity by the norm tolerances
and $\partial_X\Lambda_x=O(s^8)$ since $x=s^8 V^8X$.
The symmetric part of $\partial_X f$ is therefore uniformly
negative definite. Expanding the squared norm on unit vectors
gives $\|I+\delta\partial_X f\|\le1-c_8\delta$.
The $O(\nu)$ terms in this derivative are $o(\delta)$, so in
the third inequality of \cref{eq:slowder} we may replace
$1+C\delta$ by $1-c_9\delta$ for $c_9>0$.

Sum the first and third inequalities on any remaining prefix.
Including the bounded starting terms gives
\[
 \sum z_*\le C+C\sum(d+y),\qquad
 \sum y\le C/\delta+C\sum d+C(\nu/\delta)\sum z_* .
\]
Absorb the last term after substitution to obtain
$\sum(y+z_*)\le C/\delta+C\sum d$. Thus the middle inequality
gives $d_n\le o(1)+C\nu\sum_{j<n}d_j$ on this part of the wait,
where $\nu/\delta=o(1)$ is included in the first term.
Discrete Gronwall gives $\sup d=o(1)$ since $\nu N_w\le10/H$.
For the two remaining derivatives, geometric summation yields
\[
 \sup y\le C(1+\sup d)+C(\nu/\delta)\sup z_*,
 \qquad \sup z_*\le C(1+\sup d+\sup y).
\]
Both suprema are bounded. All bounds are uniform in $\beta$.
In the first $T_0$ steps the geometric estimate for $e$ holds
also for its supremum over $D$, by taking suprema before summing.
Afterwards $\sum\sup_D e_n=O(\nu N_w)$. Together with the
geometric bound on $|E_n|$ this gives the claimed $C^1$ sum.
\end{proof}

\paragraph{Recovering the input interval.}
\begin{proof}[Proof of \cref{lem:return}]
We now locate one integer time valid for a whole interval
of inputs, prove that this is their first return and check the
incoming bounds in the new parameter.

\emph{Repaying the deficit.}
When $q=0$, the updates of $U$ and $Z$ contain the same
tracking error with coefficients $-B$ and $-\gamma(1-z)$.
Thus the choice $J_{\rm eff}=(U+W/\gamma)/p_0$ gives the exact
identity
\begin{equation}\label{eq:effective}
 p_0\Delta J_{\rm eff}=h-Bz(z-P)+(B/\gamma)\Delta(b_zP/(1-P)).
\end{equation}
For $n\le T_0$ its sum gives $J_{\rm eff}(n)-J_{\rm eff}(0)=o(1)$.
Indeed $T_0 H\nu=o(1)$, the tracking contribution after division
by $p_0$ is $O(p_0\sum |E_n|)$, and $V,b_z$ change by $o(1)$
on this prefix. Moreover
\[
 W_n/p_0=-\frac{B b_z E_n}{(1-z)(1-P)},\qquad
 |E_n|\le .95^n E_0+20C_P\nu .
\]
Since $E_0>0$, $z,P=O(p_0)$ and the variation of $b_z$ is
$O(p_0^2)$, we have $W_n/p_0\ge W_0/p_0-o(1)$. Hence
$U_n/p_0\le U_0/p_0+o(1)<0$ by the strict margin in
\cref{eq:afterclip}. After $T_0$, \cref{cl:track} gives
$|W|\le Cp_0\nu$ independently of $H$. We choose $C_*$ with
slack for this bound and then take $H$ large enough that
$\Delta U=h-Bp_0 E\ge .98h$.

\emph{A uniform crossing estimate.}
For any fixed integer $T_0\le n\le N_w$, sum
\cref{eq:effective} from zero. In units of $p_0$ the second term
sums to $O_{C^1}(p_0)$ by \cref{cl:waitder}, since $z=p_0(V^4+E)$.
The last term telescopes. Its contribution is
$O_{C^1}(1/H)+o_{C^1}(1)$ since $V=1+O(1/H)+o(1)$,
$\Delta b_z$ has summable absolute values of order $p_0^2$ and
$S_\beta=o(1)$. For the first term, use $h/p_0=H\nu V^{m+2}$,
$nH\nu\le10$ and $V_\beta=o(1)$. Thus the sum is
$nH\nu+O_{C^1}(1/H)+o_{C^1}(1)$. As $W_n/p_0=O_{C^1}(\nu)$
after $T_0$, \cref{eq:landing} gives
\begin{equation}\label{eq:crossing}
 U_n/p_0\simeq-2d_0a_*(\beta)+nH\nu .
\end{equation}

\emph{One integer for all retained inputs.}
Let $\beta_c$ be the midpoint of $D$. Round
$2d_0a_*(\beta_c)/(H\nu)$ to the nearest integer $t$.
By \cref{eq:window}, $2d_0a_*$ lies in a compact subinterval of
$(0,10)$, so $T_0<t\le N_w$ and $t\asymp1/(H\nu)$.
The leading expression in \cref{eq:crossing} has opposite signs
at the two endpoints of $D$, with absolute values at least
$d_0 C_f l_J |D|-H\nu/2$. This is bounded away from zero,
as is the magnitude of its negative derivative.
The $C^1$ errors can be taken smaller than both margins.

Write $F_t=U_t/p_0$. The new parameter is
$\beta'=F_t/(H\nu V_t^{m+2})$. Its derivative is
\[
 \frac{d\beta'}{d\beta}
 =\frac{\partial_\beta F_t-(m+2)F_t V_{t,\beta}/V_t}{H\nu V_t^{m+2}}.
\]
Since $F_t=O(1)$ and $V_{t,\beta}=o(1)$, this derivative is
negative with magnitude $\asymp1/(H\nu)$. The endpoint values
straddle $I$, so the closed preimage of $I$ is a nonempty interval
mapped diffeomorphically onto $I$.

On this preimage $0<U_t\le.95h(v_t)$, whereas
$U_t-U_{t-1}\ge.98h(v_{t-1})$ and $h(v_t)/h(v_{t-1})=1+o(1)$.
Thus $U_{t-1}<0$. Monotonicity after $T_0$ and the earlier
sign check give $U_n<0$ for every $0\le n<t$. Hence forcing
$q=0$ has changed none of the updates through the return.

\emph{Restoring the incoming bounds.}
The elapsed time is $T=2J+2+t\asymp1/(H\nu)$. At return,
$|X-C_i|=O(\nu/\delta)=O(s^{14})$ by \cref{cl:track}, since
$H(\nu/\delta)|\log s|\to0$. Let $s'$ be $v$ at the midpoint
of the new parameter interval. Then $s'/s=1+O(1/H)+o(1)$.
Changing the normalization of $V$ multiplies its derivative
by the fixed factor $s/s'$. By \cref{cl:waitder} and the inverse
derivative bound,
\[
 |S_{\beta'}|+|X_{\beta'}|=O(H\nu)=o(s'),\qquad
 |W_{\beta'}|=O(p_0\nu H\nu).
\]
The slack in $C_*$ gives $|W|\le C_*(s')^{m+2}/2$ and leaves
room for this last derivative. By definition $U=\beta'h(v)$.
This restores \cref{eq:incoming}.

\emph{Endpoint changes.}
The pulse costs $O((J+1)p_0^2)$ in total variation of $R$ by
\cref{eq:fast}. The wait costs $O(p_0^2)$ by \cref{cl:track}.
During the pulse and the first $O(\delta^{-1}|\log s|)$ waiting
steps, the changes in $v,u$ are $o(s/H),o(s^2/H)$ at fixed $H$.
Indeed in $\Delta V$ the tracking terms sum to $O(s^6)$ and
the other terms cost $O(\nu)$ per step. The $u$ increments are
$O(s^m)$ throughout. Thereafter
$K=m(\sigma_i+\tau_i u)+o(1)$ and $A_1=\tau_i+o(1)$.
The tracking term in $D_v/s$ is $O(s^6\nu)$.
Since $|u|\le1/4$, the remaining $\asymp1/(H\nu)$ updates satisfy
$\sigma_i D_v\asymp s^{m-1}$ and $\tau_i D_u\asymp s^m$.
Their interior coefficients are positive and bounded away from
zero and infinity. Summing gives the signed endpoint bounds in
\cref{eq:return}, with $|V-1|\le C/H+o(1)$ and
$|u-u_{\rm in}|\le Cs^2/H$ throughout.
\end{proof}

\subsection{Choosing One Initial Score for All Returns}\label{app:travel}

\begin{proof}[Proof of \cref{lem:travel}]
\emph{Choosing the scale.}
Fix $H$ as in \cref{lem:return}, increasing it as needed below,
then take $N$ large and put $\ell_n=(N+n)^{-1/2}$.
Start at $v=\ell_0$, $u=W=0$, $X=C_1$, varying only $\beta$.
At return $n$ let $s_n,\bar u_n$ be the midpoint values.
Choose the negative sign for $\Delta v$ if $s_n\ge\ell_n$
and the positive sign otherwise. By \cref{eq:incoming},
$|v_n-s_n|\le 7s_n^2/10$ and $|u_n-\bar u_n|\le7s_n/10$.
The relative step of $v$ lies between $c'/H$ and $C'/H$ in
magnitude. Thus $\ell_n/2\le v_n\le2\ell_n$ persists. Indeed
on a decreasing step $v_n\ge9\ell_n/10$, on an increasing step
$v_n\le11\ell_n/10$, and we choose $C'/H<1/10$ and
$\ell_n/\ell_{n+1}<1+c'/(2H)$.

\emph{Reversals.}
Start upwards, reverse at $\bar u_n\ge1/10$, then reverse again
at $\bar u_n\le-1/10$, and repeat. On an upward step the
endpoint increases and stays below $1/10+O(s_n)<1/5$.
The downward case is symmetric. The within-step bound keeps
$|u|<1/4$ even at a reversal. The total norm and score variation
is bounded by $C\sum_{n\ge0}(N+n)^{-4}\log(N+n)$, arbitrarily
small for large $N$. Applied up to a first exit these bounds
rule it out. Since each return maps its chosen subinterval onto $I$, the
successive preimages are nonempty nested closed intervals of
the original parameter. Their intersection fixes one initial
score for all returns. No later choice changes the game.

\emph{Time spent on each side.}
On this one trajectory, segment $n$ lasts
$\asymp(N+n)^{m/2-1}$ rounds and has net displacement in $u$
of magnitude $\asymp1/(N+n)$. Its internal oscillation is
$O(1/(N+n))$. The harmonic series forces infinitely many
reversals whose endpoints tend alternately to $\pm1/10$.
For successive reversal indices $j,k$ the distance traveled
between endpoints is bounded above and away from zero. Summing
the harmonic bounds puts $(N+k)/(N+j)$ between constants
strictly above one and finite. A prefix ending in segment $n$
therefore contains a completed crossing with $N+j\asymp N+n$.
Its first and last sufficiently small constant fractions of
$N+n$ segments lie on opposite sides beyond $\pm1/20$.
Each group accounts for $\Omega((N+n)^{m/2})$ rounds out of
$O((N+n)^{m/2})$.
\end{proof}

\section{Extensions}\label{app:extensions}

\subsection{Initial Scores and Weighted Potentials}\label{app:weighted}

The convergence statements in parts (i) and (ii) of \cref{thm:order}
allow any consistent finite initial scores. For RM$+$ take the positive part before the first
update. The only change in the alternating argument is the initial term
in the bound on the norms. Summing \cref{eq:step} gives
\[
 \sum_i \frac{r_i^t}{\sqrt{m_i}}
 \le \sum_i \frac{r_i^0}{\sqrt{m_i}}+\Phi(x^t)-\Phi(x^0).
\]
A player whose norm stays zero remains fixed. Every other norm is bounded
away from zero after a finite prefix. These are the bounds used in
Appendix~\ref{app:alternating}. For a quadratic potential the excursion argument uses
the initialization only through \cref{lem:step}, which already allows
consistent scores.
The uniform error bounds of \cref{prop:rates} retain their original
initialization.

In a weighted potential game \citep{monderer96}, player $i$'s gains
are $w_i>0$ times the corresponding potential differences. Divide her
initial scores and all subsequent gains by $w_i$. Taking positive parts
commutes with this scaling, and normalization cancels it. Zero positive
mass leaves the previous strategy unchanged. The strategies therefore
coincide in every round. If $G_\Phi$ denotes the gap in the common-payoff
game, then $(\min_i w_i)G_\Phi\le G\le(\max_i w_i)G_\Phi$. This transfers
the conclusions of parts (i) and (ii) and the rates for individual runs.

\begin{algorithm}[htbp]
\caption{One round with full expected payoffs}\label{alg:full}
\begin{algorithmic}[1]
\REQUIRE Profile $x$, scores $R$, a permutation $\pi$, update order, and a fixed rule RM or RM$+$ for each player.
\STATE $y\gets x$ \hfill (copy the profile)
\FOR{$i$ in order $\pi$}
  \STATE $\zeta\gets x$ for simultaneous updates, or $\zeta\gets y$ for alternating updates
  \STATE $v_a\gets f_i(a,\zeta_{-i})$ for every $a\in A_i$
  \STATE $R_i\gets R_i+v-\langle \zeta_i,v\rangle\mathbf 1$
  \STATE $Q_i\gets [R_i]_+$
  \IF{player $i$ uses RM$+$}
    \STATE $R_i\gets Q_i$
  \ENDIF
  \IF{$\|Q_i\|_1>0$}
    \STATE $y_i\gets Q_i/\|Q_i\|_1$
  \ENDIF
\ENDFOR
\STATE \textbf{return} $(y,R)$
\end{algorithmic}
\end{algorithm}

\subsection{An Explicit Rate for Higher-Degree Potentials}\label{app:degree}

For alternating play let $d\ge3$ bound the degree of $\Phi$ on the
affine hull, $D=\max\{1,\sum_i(m_i-1)\}$ and $b=d(3d-3)^{D-1}$.
Then for each run, with limit $x^*$,
\begin{equation}\label{eq:polyrate}
 \|x^t-x^*\|+G_t=O(t^{-1/(b-2)}).
\end{equation}

We only need to specify the exponent in Appendix~\ref{app:alternating}.
On a face of dimension $s>0$, use orthonormal affine coordinates
and subtract the limiting value $\ell$. At a critical point of that
level, translate the point to the origin. If the resulting polynomial
has degree $k\ge2$, its value and gradient vanish there. The gradient
inequality of \citet{dacunto05} thus applies with exponent
$1-1/[k(3k-3)^{s-1}]$. Since $s\le D$ and $k\le d$, whenever
$|\Phi-\ell|\le1$ we may increase that exponent to $\theta=1-1/b$.
Constant restrictions and vertices are immediate at the target level.
At noncritical points the gradient stays bounded away from zero.
Compactness and finiteness of the faces make the bound uniform near
the level.

For $E_t=\ell-\Phi(x^t)$, the length estimate \eqref{eq:length}
bounds the remaining path by $O(E_t^{1-\theta})$. A zero error ends
the path. Otherwise $E_t-E_{t+1}\ge c E_t^{2\theta}$, so convexity
makes $E_t^{-(2\theta-1)}$ increase by at least $c(2\theta-1)$ per
round on the tail. The length bound and Lipschitz continuity of $G$
give \cref{eq:polyrate}.

\subsection{A Random Common Payoff Table}\label{app:tensor}

The conclusion of \cref{thm:order}(iv) also holds when the common
payoff table has a joint density in the space of all tables.
The coordinates may be dependent.

Fix one reference action per player. The functions
$\mathbf 1\{s_i=a\}$ of the pure profile $s$, one for every
nonreference action $a$, are linearly independent. Indeed, evaluate
a linear combination at a profile with just one nonreference action.
Complete them to a basis of tables. Conditional on almost every value
of the remaining coefficients, the coefficients of these indicators
have a joint density by the linear change of variables and Fubini's
theorem. Their map to action differences on any face is onto, even
if the reference action is absent there. Thus the regular-value
argument of Appendix~\ref{app:generic} applies conditionally.
Integrating gives the claim for all starting profiles at once.

In particular the set of common-payoff tables on which some
zero-score start fails to converge has Lebesgue measure zero.
Equalities among copies can restrict a family of games to a
lower-dimensional subspace, where this measure statement alone
gives no conclusion.

\subsection{Fixed Deviations and Realized Actions}\label{app:average}

For two players in a finite exact potential game, start at zero scores
and update the row player first in every round. Under RM or RM$+$ let
$\mu_T=T^{-1}\sum_{t=1}^T x_1^t\otimes x_2^t$, $m=\max(m_1,m_2)$
and $\Delta_\Phi=\max\Phi-\min\Phi$.
The distribution $\mu_T$ is a $(\sqrt m+1)\Delta_\Phi/T$-approximate
coarse correlated equilibrium. In other words, every player $i$ and
fixed action $a$ satisfy
\[
 \mathbb E_{s\sim\mu_T}\big[f_i(a,s_{-i})-f_i(s)\big]
 \le \frac{(\sqrt m+1)\Delta_\Phi}{T}.
\]
Indeed, \cref{eq:step} bounds each score above by
$\sqrt{m_i}\Delta_\Phi$. Clipping can only increase the stored score
relative to the sum of the gains. For the row player the relevant
gains occur at updates $2,\ldots,T+1$. Omitting the first gain costs
at most $\Delta_\Phi$. For the column player each post-update gain is
at most the gain immediately before that update since the row mixture
is fixed and $J_2\ge0$. Summing and dividing by $T$ gives the bound.

This calculation averages product distributions from a full-feedback
run. In \cref{prop:draw} each draw also changes the scores. In
Algorithm~\ref{alg:sampled} all players use the same realized profile
and compare with their realized payoff. If all scores are nonpositive,
the next draw is uniform \citep[Section~3]{marden07}.

\begin{algorithm}[H]
\caption{One simultaneous round of RM with realized actions and all counterfactual payoffs}
\label{alg:sampled}
\begin{algorithmic}[1]
\REQUIRE Profile $x$ and signed scores $R$.
\STATE Draw $s_i\sim x_i$ independently for all players and form $s=(s_i)_i$.
\FORALL{players $i$}
  \STATE $R_{ia}\gets R_{ia}+f_i(a,s_{-i})-f_i(s)$ for every $a\in A_i$
  \STATE $Q_i\gets [R_i]_+$
  \IF{$\|Q_i\|_1>0$}
    \STATE $y_i\gets Q_i/\|Q_i\|_1$
  \ELSE
    \STATE $y_i\gets\mathbf 1/m_i$
  \ENDIF
\ENDFOR
\STATE \textbf{return} the draw $s$ and the next state $(y,R)$
\end{algorithmic}
\end{algorithm}

\subsection{Three Binary Players}\label{app:binary}

In every three-player exact potential game with two actions per player,
simultaneous RM with full expected payoffs converges from zero scores
and any initial profile to a single Nash equilibrium. Thus the binary
example in \cref{thm:order}(iii) requires at least four players.

\begin{proof}
Write $u,v,w$ for the probabilities of action $1$ and $f(u,v,w)$
for the potential. If some $r_i$ stays zero, that player never moves.
Fixing her strategy leaves a potential of degree at most two.
Thus \cref{thm:order}(ii) gives convergence in this case and also
when the coefficient of $uvw$ vanishes. By \cref{lem:step} any limit
of the full run is Nash. Henceforth the cubic coefficient is nonzero
and $r_i\to\rho_i>0$ for every player.

\emph{Local supports.}
Suppose the run has several limit points. As in
Appendix~\ref{app:quadratic}, we choose a limit point $p$ maximizing
$\sum_i(|I_i|-|N_i|)$, where $I_i=\supp p_i$ and
$N_i=\{a:g_{ia}(p)=0\}$. Nearby limit points have the same sets,
and late visits satisfy $I_i\subseteq\supp x_i^t\subseteq N_i$.
If any $N_i$ is a singleton, the potential on the product of the
faces spanned by the $N_i$ has degree at most two. The excursion
argument in Appendix~\ref{app:quadratic} uses only this restriction
and gives a contradiction. Thus both actions have zero gain for
each player at every nearby limit point, so $\nabla f=0$ there.

We may choose $p$ anew among these limit points. None is isolated,
since the steps vanish and repeated exits from any sufficiently
small ball give a limit point on its boundary. In particular at
least one player mixes, as fixed singleton supports determine a
single profile. In each case we take passages starting arbitrarily
near the chosen $p$ and ending at the first exit from a small ball
about it. We take a subsequence whose endpoints tend to $p$ and
to a boundary point $y$, respectively. The pure players at $p$
use the same pure actions at $y$. It suffices to show that every
mixed player also uses the same strategy at the two points.

For a player mixing at $p$, both scores stay positive through each
late update in the ball. For instance, the player using probability
$u$ has gains $-u f_u$ and $(1-u)f_u$. Normalization gives
\[
 \Delta u=\lambda_u f_u,\qquad
 \lambda_u=\frac{u^2+(1-u)^2}{\|Q_i'\|_1}.
\]
All such coefficients are bounded above and away from zero by
\cref{lem:step} and $\rho_i>0$.

\emph{All three players mix.}
Translate the coordinates to $U,V,W$ to remove the quadratic terms.
Indeed, the three shifts independently cancel the coefficients
of $vw,uw,uv$ since the cubic coefficient $h$ is nonzero. We obtain
\[
 f=hUVW+aU+bV+cW+\text{constant}.
\]
Stationarity fixes the three products $VW,UW,UV$. If all are nonzero
there are only finitely many solutions. Exactly two cannot be nonzero.
One nonzero product gives a hyperbola in a coordinate plane. If all
vanish, the solutions lie on the coordinate axes, and we choose a
limit point away from their intersection. Thus locally the stationary
set is a smooth curve. The Hessian has rank two along it, since its
diagonal vanishes and its three off-diagonal entries $hU,hV,hW$
include both a zero and a nonzero entry.

Parametrize the curve by probability profiles $p(s)$ with $p(0)=p$
and $\dot p(s)\ne0$. To measure displacement along the curve in
score coordinates, define $s=s(Q,r)$ near
$Q_i(p)=\rho_i p_i/\|p_i\|$, $r_i=\rho_i$, by
\[
 \sum_i \dot p_i(s)\cdot
 \left(Q_i-r_i\,\frac{p_i(s)}{\|p_i(s)\|}\right)=0 .
\]
At $Q_i=r_i p_i(s)/\|p_i(s)\|$, the derivative of the left side
with respect to $s$ is
\[
 -\sum_i r_i\,\dot p_i(s)^\top
       \nabla^2\|\cdot\|(p_i(s))\,\dot p_i(s)<0 .
\]
Indeed, each nonzero tangent sums to zero and cannot be parallel
to a probability vector. The implicit function theorem gives a
smooth local solution.

Write $d=(d_i)_i$. We claim $\|x-p(s(Q,r))\|\le C\|d\|$.
Two components of $\nabla f$ with independent differentials,
together with a coordinate along the curve, give local coordinates
by the inverse function theorem. Setting the first two to zero
gives a point on the curve within $C\|\nabla f\|$ of $x$.
Each partial derivative is the difference of the two components
of $d_i$. Comparing with that curve point at the same $r$ proves
the claim, since $Q_i=r_i x_i/\|x_i\|$ and the implicit solution
are locally Lipschitz.

At fixed $r$, the numerator in the implicit derivative along $d$
is, up to sign,
\[
 \sum_i \dot p_i(s)\cdot d_i
 =D\Phi(x)[\dot p(s)]=O(\|x-p(s)\|^2).
\]
The equality uses $d_i=g_i(x)$ and the zero sums of the tangents.
The constant term vanishes by stationarity. Differentiating
stationarity along the curve shows that the Hessian on the affine
hull annihilates its tangent, so the linear term also vanishes.
Taylor expansion and monotonicity of the norms now give
\[
 |\Delta s|\le C\left(\|d\|^2+\sum_i\Delta r_i\right).
\]
By \cref{lem:step} the sum over each passage tends to zero.
At its limiting endpoints the scores are $Q_i(p)$ and
$Q_i(y)=\rho_i y_i/\|y_i\|$. Hence the two points have the same
curve parameter, contradicting $y\ne p$.

\emph{Two players mix.}
Relabel so that $w=0$ at nearby limit points. A nonconstant
biaffine function $f(u,v,0)$ has at most one critical point.
Since the limit points are nonisolated, we must have
$f=\text{constant}+wL(u,v)$. All nearby limit points satisfy
$L=0$. The cubic term makes $L$ nonconstant, so we can choose
$p$ where $\nabla L\ne0$. In a sufficiently small ball,
\[
 \Delta L
 =w(\lambda_u L_u^2+\lambda_v L_v^2)+O(w^2)\ge c w,\qquad
 |\Delta u|+|\Delta v|\le Cw .
\]
Both endpoints tend to points where $L=0$. Summing shows that
the total motion of the two mixed players tends to zero.

\emph{One player mixes.}
Relabel so that $v=w=0$ at nearby limit points. Along this line,
$f_u,f_v,f_w$ vanish at infinitely many values of $u$. Hence
$f=\text{constant}+vwN(u)$ for a nonzero affine function $N$.
We choose $p$ where $|N|$ is bounded away from zero locally.
Then $|\Delta u|\le Cvw$.

When $vw>0$, the two actions played with probabilities $v,w$
have gains $(1-v)wN$ and $(1-w)vN$. If both stay in use, their
terms $d_{ia}g_{ia}$ sum to at least $c(v^2+w^2)$. If the action
played with probability $v$ drops out, then $d_{ia}=-Q_{ia}$,
$Q_{ia}=\|Q_i\|_1v\ge c v$ and its gain is negative with magnitude
at least $c w$. This term alone contributes at least $c'vw$.
The same bound holds if the other action drops out. All terms
are nonnegative, and \cref{eq:step,lem:step} give
\[
 \sum_{t,i,a} d_{ia}^t g_{ia}(x^t)
 =\sum_{t,i}\|Q_i^{t+1}\|_1 J_i^t<\infty .
\]
Thus the total change in $u$ on each passage tends to zero as well.
In all cases we obtain $y=p$, contrary to the fixed exit radius.
\end{proof}

\subsection{Parameter Choices for the Return Map}\label{app:parameters}

The constants in \cref{lem:return} serve two purposes. A pulse must
end over a wide enough range of amplitudes to reach every label, and
the error at the next return must fit the same bound as at entry.
We describe the choices in the order in which we can fix them.

\paragraph{Amplification and exit.}
We choose the coefficient $-9/2$ in \cref{eq:poly} so that the
positive branch of the affine approximation has coefficient $-8$ at
$a=b=1$. This gives $U'\le-4U$ in the initial cone as soon as
$U\ge h_0/4$, explaining the left endpoint of $I$. The choice
$\gamma=19/10$ makes the multiplier for the tracking error
$-\kappa=-9/10$ at unit step size.
To double the amplitude in two steps, we require the homogeneous
update to send $(1,-r_f)$ to $(-8-r_f,c)$ and then to
$(2,-2r_f)$. In the notation of \cref{app:return} this gives
\[
 c-8-r_f=2,\qquad \kappa c=2r_f,\qquad B^2=c-\kappa r_f .
\]
Thus $c=200/11$, $r_f=90/11$ and $B^2=119/11$.
The factor $C_f$ in \cref{eq:affine} is the reciprocal of the
inner product of the two leading eigenvectors in that normalization.
The coefficient $4/3$ in \cref{eq:landing} sums the squares of
successive amplitudes relative to the last one.

At the first truncation we need the preceding odd peak below
threshold and the current one above it. We also need $U<0$ and
$0<E_0<.8$ after the next update. In the leading terms these
requirements read
\[
 1/\lambda_f<\zeta_*<1,\qquad
 2-c+c\zeta_*<0,\qquad 0<\gamma-1/\zeta_*<.8 .
\]
The interval $[.54,.87]$ leaves strict margins throughout for
$1.99\le\lambda_f\le2.01$. In particular $2-c+c\zeta_*\le-4/11$.
The effective deficit has coefficient
$2d_0=c(1-1/\gamma)-2$, giving $d_0=691/209$.
Since $a_*=B/(c\zeta_*)$, the waiting horizon $10/(H\nu)$
exceeds the leading repayment time uniformly.

\paragraph{The grid and the polynomial.}
The right endpoint $.95$ of $I$ leaves room below the eventual
increment $.98h$ and gives enough variation in $\log(\beta+2)$.
Even at $\lambda_f=2.01$ the excess over the gap is
\[
 \log(2.95/2.25)-\log(.54\cdot 2.01/.87)>.04 .
\]
Splitting the excess in two and then squaring the amplitude
leaves at least $.04$ in log displacement. Each label recurs
every $.004$, so we can use grid points a fixed distance from
the endpoints. We now fix the regions and polynomials of
\cref{sec:field}. In the disk coordinates the initial gaps are
below $1/16$ at the assigned points and equal to one at the
boundary. This leaves room for the bounds $1/8$ and $3/4$
after approximation and for the invariant sublevel $1/4$ in
\cref{eq:attract}. In each of the finitely many prescribed
neighborhoods we reserve half the radius for errors.
Since $\partial_\beta a_*=a_*/(\beta+2)$ is bounded above and
away from zero, the retained intervals have a common positive
lower bound on length. This fixes the margins needed both for
landing and for the opposite endpoint signs in \cref{eq:crossing}.

We next take $m>\max\{32,8\deg A_0,8\deg A_1\}$ integral.
The powers match the two motions. A pulse of size $p_0=s^4$
moves $x_1$ by order $s^8$, and the forcing $h_0=Hp_0\nu$
repays a deficit of order $p_0$ in order $1/(H\nu)$ steps.
The degree bound clears the denominators in $X=x/v^8$.
The bound $m>32$ gives $\delta s^{m-8}=o(\nu)$ in
\cref{eq:attract} and makes the norm variation during the wait
$O(p_0^2)$.

\paragraph{Tolerances and forcing.}
We first restrict the doubled score and norm tolerances so the
spectral bounds above hold, $|1-\gamma\lambda_z|<.94$ for small
$s$, and the contraction near each center persists. All three
conditions hold strictly at the limiting coefficients.
We fix a neighborhood of $V=1$ on which $V^4\ge.9$ and
$1/2\le V^{m+2}\le2$. On these fixed sets we can make the
$O(\epsilon_0)$ errors smaller than a third of every required
margin by decreasing $\epsilon_0$.

The constant $C_P$ in \cref{eq:tracking} is independent of $H$
because $q=0$ during the wait. We may take
\[
 C_*\ge16B(1+20C_P),\qquad H\ge100B(1+20C_P).
\]
Indeed, once $C_Ps^6\le.01$, the tracking multiplier is at most
$.95$ in modulus, giving the sum $1/(1-.95)=20$.
After $T_0$ we have $|E|\le(1+20C_P)\nu$. Thus
\[
 |W|\le4B(1+20C_P)p_0\nu\le \tfrac12 C_*(s')^{m+2},
 \qquad
 \frac{Bp_0|E|}{h(v)}\le\frac{2B(1+20C_P)}{H}\le .02 .
\]
The first inequality leaves half the incoming bound for the
derivative after reparametrization. With $C_*$ fixed we increase
$H$ until the $O((1+C_*)/H)$ errors use less than another third
of the margins and the variation of $V$ fits its neighborhood.
We can also impose the relative step bound in \cref{lem:travel}
at this point.

\paragraph{Initial scale and integer times.}
With $H$ fixed we take $s$ small enough for the remaining errors,
including $H\nu/2$ from rounding the return time. In particular
$H\nu\le s^6$ and $H(\nu/\delta)|\log s|=Hs^{14}|\log s|\to0$.
For the contraction factor $\theta_1$ of \cref{eq:slowder}, we
may take $T_0=\lceil(m+1)|\log s|/|\log\theta_1|\rceil$ so that
$T_0\theta_1^{T_0-1}=o(\nu)$. Both this tracking time and the
attraction time $O(\delta^{-1}|\log s|)$ fit inside the wait.
Taking $N$ large in \cref{lem:travel} keeps
all scales in this range and the cumulative norm and score
variation within $\epsilon_0$. The integers $J,T_0,t$ in
\cref{app:return} may depend on the incoming curve and label.
Each is fixed across the interval on which we differentiate.

\paragraph{The numerical illustration.}
For \cref{fig:pulse} we use one quadratic region centered at
$C_1=(0,1)$ and set
\[
 A(X,u)=1+u-\|X-C_1\|^2,\qquad
 m=36,\quad H=4.5\cdot10^{22},\quad s=.15 .
\]
These choices satisfy $m>32$, $m>8\deg A_0$ and the scale
condition used in \cref{cl:fast},
\[
 H\nu=Hs^{34}\approx4.36833\cdot10^{-6}
 <s^6=1.1390625\cdot10^{-5}.
\]
We start at $v=s$, $u=0$, $X=C_1$, with the four interior norms
equal to $r_*$, $b_q=b_z=1$, $Z=s^4/(1-s^4)$ and $U=\beta h(s)$.
We iterate \cref{eq:binary,eq:field} in double precision, storing
the sum and half-difference of each interior pair of scores to
retain the small centered probabilities. For panel (c) we use
$\beta=.55+j\cdot5\cdot10^{-7}$, $j=0,\ldots,12$. Panels (a)
and (b) show $j=6$.

In all 13 runs through $T=325{,}733$, $Z$ is negative only
at round 27. At round 28 the landing satisfies $\Psi_1<.00368<1/8$. The next positive
$U$ occurs at $T$, with $\|X_T-C_1\|<.06064<s$.
The sampled values of $U_T/h(v_T)$ range from about $.24117$
to $.98237$. For $j=6$, updating the original two scores per
player with 38 decimal digits gives the same two event times
and a normalized excess of $.61177$, compared with $.61175$
in double precision.

This finite experiment illustrates the return of the score within
one region. It does not test the four-region construction, the
uniform derivative bounds or the asymptotic attraction estimate
$|X-C_i|=O(s^{14})$ in \cref{cl:track}.

\subsection{Further Related Literature}\label{app:related}

\emph{One update.}
For both RM and RM$+$, the new strategy earns at least as much as the
old one against fixed opponents \citep[Theorem~5]{burch19}.
This gives $J_i\ge0$ in \cref{eq:step}. When all players move at once,
we also need to control the error in \cref{eq:rounderror}.
In potential games, \citet{anagnostides26lazy} bound the time to reach
an approximate equilibrium for alternating no-regret dynamics that skip
updates below a prescribed payoff gain. The rules in \cref{thm:order}
impose no such threshold.

\emph{Variants of regret matching.}
\citet{farina21} recover RM and RM$+$ by using follow the regularized
leader and online mirror descent, respectively, to select halfspaces
in Blackwell's approachability algorithm.
In two-player zero-sum games, certain extragradient and predictive
variants of RM$+$ converge to a single Nash equilibrium
\citep{cai25last,nguyen26}. \citet{zhang26scale} introduce the
scale-invariant method IREG-PRM$+$ and analyze its average and best
iterates. \citet{li26scale} prove that its last iterate converges to a
single Nash equilibrium in every zero-sum matrix game.

\end{document}